\PassOptionsToPackage{unicode}{hyperref}
\PassOptionsToPackage{hyphens}{url}
\PassOptionsToPackage{dvipsnames,svgnames,x11names}{xcolor}
\documentclass[
  11pt]{article}

\usepackage{amsmath,amssymb}
\usepackage{iftex}
\ifPDFTeX
  \usepackage[T1]{fontenc}
  \usepackage[utf8]{inputenc}
  \usepackage{textcomp} 
\else 
  \usepackage{unicode-math}
  \defaultfontfeatures{Scale=MatchLowercase}
  \defaultfontfeatures[\rmfamily]{Ligatures=TeX,Scale=1}
\fi
\usepackage{lmodern}
\ifPDFTeX\else  
\fi
\IfFileExists{upquote.sty}{\usepackage{upquote}}{}
\IfFileExists{microtype.sty}{
  \usepackage[]{microtype}
  \UseMicrotypeSet[protrusion]{basicmath} 
}{}
\makeatletter
\@ifundefined{KOMAClassName}{
  \IfFileExists{parskip.sty}{%
    \usepackage{parskip}
  }{
    \setlength{\parindent}{0pt}
    \setlength{\parskip}{6pt plus 2pt minus 1pt}}
}{
  \KOMAoptions{parskip=half}}
\makeatother
\usepackage{xcolor}
\makeatletter
\ifx\paragraph\undefined\else
  \let\oldparagraph\paragraph
  \renewcommand{\paragraph}{
    \@ifstar
      \xxxParagraphStar
      \xxxParagraphNoStar
  }
  \newcommand{\xxxParagraphStar}[1]{\oldparagraph*{#1}\mbox{}}
  \newcommand{\xxxParagraphNoStar}[1]{\oldparagraph{#1}\mbox{}}
\fi
\ifx\subparagraph\undefined\else
  \let\oldsubparagraph\subparagraph
  \renewcommand{\subparagraph}{
    \@ifstar
      \xxxSubParagraphStar
      \xxxSubParagraphNoStar
  }
  \newcommand{\xxxSubParagraphStar}[1]{\oldsubparagraph*{#1}\mbox{}}
  \newcommand{\xxxSubParagraphNoStar}[1]{\oldsubparagraph{#1}\mbox{}}
\fi
\makeatother

\usepackage{longtable,booktabs,array}
\usepackage{calc} 
\usepackage{etoolbox}
\makeatletter
\patchcmd\longtable{\par}{\if@noskipsec\mbox{}\fi\par}{}{}
\makeatother
\IfFileExists{footnotehyper.sty}{\usepackage{footnotehyper}}{\usepackage{footnote}}
\makesavenoteenv{longtable}
\usepackage{graphicx}
\makeatletter
\def\maxwidth{\ifdim\Gin@nat@width>\linewidth\linewidth\else\Gin@nat@width\fi}
\def\maxheight{\ifdim\Gin@nat@height>\textheight\textheight\else\Gin@nat@height\fi}
\makeatother
\setkeys{Gin}{width=\maxwidth,height=\maxheight,keepaspectratio}
\makeatletter
\def\fps@figure{htbp}
\makeatother

\usepackage[letterpaper,margin=1in]{geometry}
\makeatletter
\@ifpackageloaded{caption}{}{\usepackage{caption}}
\AtBeginDocument{%
\ifdefined\contentsname
  \renewcommand*\contentsname{Table of contents}
\else
  \newcommand\contentsname{Table of contents}
\fi
\ifdefined\listfigurename
  \renewcommand*\listfigurename{List of Figures}
\else
  \newcommand\listfigurename{List of Figures}
\fi
\ifdefined\listtablename
  \renewcommand*\listtablename{List of Tables}
\else
  \newcommand\listtablename{List of Tables}
\fi
\ifdefined\figurename
  \renewcommand*\figurename{Figure}
\else
  \newcommand\figurename{Figure}
\fi
\ifdefined\tablename
  \renewcommand*\tablename{Table}
\else
  \newcommand\tablename{Table}
\fi
}
\@ifpackageloaded{float}{}{\usepackage{float}}
\floatstyle{ruled}
\@ifundefined{c@chapter}{\newfloat{codelisting}{h}{lop}}{\newfloat{codelisting}{h}{lop}[chapter]}
\floatname{codelisting}{Listing}

\makeatother
\makeatletter
\@ifpackageloaded{caption}{}{\usepackage{caption}}
\@ifpackageloaded{subcaption}{}{\usepackage{subcaption}}
\makeatother

\ifLuaTeX
  \usepackage{selnolig}  
\fi
\usepackage[authoryear,round]{natbib}
\usepackage{bookmark}

\IfFileExists{xurl.sty}{\usepackage{xurl}}{} 
\hypersetup{
  pdftitle={Adaptive Decision Boundaries for Bayesian Optimal Interval Dose-Finding Designs},
  pdfauthor={Shuo Wang; Harry Saxton; Kentaro Takeda; Yue Wang},
  pdfkeywords={confidentiality; measurement; multivariate; privacy; probit.},
  colorlinks=true,
  linkcolor={blue},
  filecolor={Maroon},
  citecolor={Blue},
  urlcolor={Blue},
  pdfcreator={LaTeX via pandoc}}

\newcommand{\anon}{1}

\usepackage{setspace}
\usepackage{amsthm}
\usepackage{amsmath}
\usepackage{amsfonts}
\usepackage{dsfont}
\usepackage{algorithm}
\usepackage{algorithmic}
\usepackage{comment}
\newtheorem{theorem}{Theorem}[section]

\newtheorem{proposition}[theorem]{Proposition}

\theoremstyle{definition}

\theoremstyle{remark}
\newtheorem{remark}{Remark}[section]

\begin{document}

\def\spacingset#1{\renewcommand{\baselinestretch}%
{#1}\small\normalsize} \spacingset{1}


\if1\anon
{
  \title{\bf Data-Adaptive Decision Boundaries for Bayesian Optimal Interval Dose-Finding Designs}
  \author{
  Shuo Wang\textsuperscript{1,*},
  Harry Saxton\textsuperscript{2},
  Yue Wang\textsuperscript{3},
  Kentaro Takeda\textsuperscript{3} \\[0.5em]
  \small \textsuperscript{1}Department of Statistical Science, Duke University, Durham, NC, USA\\
  \small \textsuperscript{2}Quantitative Sciences \& Evidence Generation, Astellas Pharma Europe Ltd., Addlestone, UK\\
  \small \textsuperscript{3}Quantitative Sciences \& Evidence Generation, Astellas Pharma Global Development Inc., Northbrook, IL, USA\\[1ex]
  \small \textsuperscript{*}Correspondence: Shuo Wang
    }

  \date{}

  \maketitle
} \fi

\if0\anon
{
  \bigskip
  \bigskip
  \bigskip
  \begin{center}
    {\LARGE\bf Data-Adaptive Decision Boundaries for Bayesian Optimal Interval Dose-Finding Designs}
\end{center}
  \medskip
} \fi

\bigskip
\begin{abstract}
The Bayesian optimal interval (BOIN) design is widely used in early-phase trials because its dose-escalation rules are transparent and can be prespecified before the trial. However, its interim decisions use only current-dose data and ignore information from other doses. Trials with identical current-dose data therefore make the same decision even when their wider dose--toxicity histories differ substantially. We propose a cross-dose borrowing extension of BOIN that preserves its three-state decision structure while allowing data-adaptive boundaries. At each eligible decision, a cross-dose dose--toxicity model predicts current-dose toxicity using data from other doses. These predictions inform the prior probabilities of the three BOIN hypotheses of underdosing, target dosing, and overdosing, with their contribution tempered according to their agreement with current-dose observations. The updated priors yield adaptive decision boundaries while keeping the hypothesized toxicity probabilities fixed. Evidence favoring underdosing raises the escalation boundary, whereas evidence favoring overdosing lowers the de-escalation boundary. We also provide a rule for crossing decision boundaries. Simulations across dose--toxicity scenarios and toxicity targets compare the proposed design with fixed BOIN and other adaptive interval designs. Results show that cross-dose borrowing improves dose targeting while preserving an explicit BOIN-based allocation rule.
\end{abstract}

\noindent%
{\it Keywords:} Bayesian optimal interval design; dose finding; information borrowing; maximum tolerated dose; phase I clinical trial; self-adapting mixture prior
\vfill

\newpage

\newpage
\spacingset{2} 

\newpage

\section{Introduction}\label{sec:intro}

Phase I oncology trials aim to identify a dose with a toxicity probability close to a prespecified target while limiting patient exposure to excessively toxic doses. Traditional algorithm-based designs are straightforward to implement but may use the accumulating toxicity data inefficiently. In contrast, model-based designs, such as the continual reassessment method, borrow information across doses through a dose--toxicity model. However, their performance can be sensitive to model misspecification. Model-assisted designs were developed to combine the strengths of these two approaches by using statistically derived decision rules while retaining transparent and easy-to-implement interval-based dose escalation.

The Bayesian optimal interval (BOIN) design is a widely studied example. It compares the cumulative observed dose-limiting toxicity (DLT) rate at the current dose with prespecified escalation and de-escalation boundaries. These boundaries are derived from a local Bayesian decision problem \citep{liu2015bayesian,YuanEtAl2016}. Under the conventional equal-prior formulation, these boundaries remain fixed throughout the trial. They can therefore be tabulated before enrollment and facilitate straightforward implementation and communication~\citep{YanEtAl2020,AnanthakrishnanEtAl2022}. 

This simplicity, however, limits information borrowing. Interim decisions depend only on current-dose toxicity data. Consequently, identical current-dose data produce the same decision even when cross-dose evidence suggests different dose--toxicity relationships. Although fixed BOIN has favourable operating characteristics, it does not use observations from other doses in the current decision. This may be inefficient when those data provide credible information about whether the current dose lies below, near, or above the target toxicity region. Allowing boundaries to respond to this evidence offers a way to use accumulating trial information more fully while preserving an explicit interval-based decision framework.  

Previous extensions have introduced adaptation through sample-size-dependent boundaries or external data. Adaptive BOIN (aBOIN) moves the underdosing and overdosing reference values towards the target as the current-dose sample size increases \citep{li2020historical}. Adaptive gBOINS similarly narrows the equivalence interval and accommodates several toxicity outcome types \citep{MuEtAl2021}. Although these designs can improve performance, clear improvements over fixed BOIN often require much larger sample sizes than those typically used in phase I trials. Other approaches incorporate historical toxicity information through informative priors, toxicity skeletons, prior effective sample sizes or meta-analytic-predictive distributions \citep{li2020historical,zhou2021historical,chen2022map}. Such borrowing may improve efficiency but depends on the relevance and compatibility of external information. Despite these adaptations, dose-assignment decisions still rely mainly on information from the current dose.

We propose cross-dose borrowing BOIN (CB-BOIN), which instead uses toxicity information accumulated within the ongoing trial to adapt the current-dose boundaries. A monotone logistic working model uses data from other doses to predict toxicity at the current dose. The prediction is used to update the prior weights of BOIN's underdosing, on-target, and overdosing states while keeping their reference probabilities fixed. Model-fitting and local decision data are separated to avoid directly using the same observations in both components. Cross-dose information, however, should not override the more directly relevant current-dose observations when the two sources disagree. Borrowing is therefore tempered according to predictive agreement with the local observations, using a weight motivated by the self-adapting mixture (SAM) prior \citep{Yang2023}. This is particularly important in small phase I trials, where early decision changes can affect subsequent dose assignments. Unlike sample-size-driven shrinkage, the boundaries may move in different directions according to the cross-dose evidence, and the magnitude of the adjustment depends on predictive agreement.

The principal contributions are threefold. First, we translate within-trial cross-dose predictions into adaptive BOIN prior weights while retaining fixed, interpretable reference states. Second, we introduce agreement-based tempering to reduce borrowing when predictions conflict with local observations and recover fixed BOIN when borrowing is unavailable or disabled. Third, we provide a complete allocation rule for both ordered and crossing boundaries, together with the computational and operational components required for trial implementation. We compare the proposed design with fixed BOIN and other adaptive interval designs across a range of dose–toxicity scenarios and target toxicity probabilities. We evaluate correct dose selection as well as overdose and underdose risks.

\section{Problem Setting and the BOIN Design}
\label{sec:preliminary}

Consider a phase I dose-finding trial with $J\geq2$ ordered dose levels, indexed by $d=1,\dots,J$. Let $p_d$ denote the true probability of experiencing a dose-limiting toxicity (DLT) within a prespecified assessment window at dose level $d$. We assume a monotonic toxicity $p_1\leq\cdots\leq p_J$. The objective of the trial is to identify the maximum tolerated dose (MTD), whose toxicity probability is closest to the target DLT probability $\phi$. Patients are enrolled sequentially in cohorts $t=1,2,\dots$, and the dose for the next cohort is decided once cohort $t$ has completed its DLT assessment. Let $j=j_t$ denote the dose assigned to cohort $t$, referred to as the current dose, and let $n_{dt}$ and $y_{dt}$ denote the cumulative numbers of patients treated and of DLTs observed at dose $d$ through cohort $t$. Define $D_t=\{(d,n_{dt},y_{dt}):n_{dt}>0\}$ and $\quad D_{jt}=(n_{jt},y_{jt})$. Here, $D_t$ denotes all dose--toxicity data available after cohort $t$, and $D_{jt}$ contains the cumulative data at the current dose $j$. The observed DLT rate at the current dose is $\widehat p_{jt}=y_{jt}/n_{jt}$. Conditional on the dose assignments, DLT outcomes are assumed to be independent Bernoulli observations with probability $p_d$ at dose $d$. 

The BOIN design \citep{liu2015bayesian} determines dose assignment using current-dose data $D_{jt}$ by comparing three hypotheses $H_1:p_j=\phi_1$, $H_0:p_j=\phi$, and $H_2:p_j=\phi_2$. Here, $\phi_1$ denotes the highest toxicity probability that is deemed sub-therapeutic, such that dose escalation is required, and $\phi_2$ denotes the lowest toxicity probability that is deemed overly toxic, such that dose de-escalation is required. \citet{liu2015bayesian} recommend $\phi_1=0.6\phi$ and $\phi_2=1.4\phi$ as default values. Accordingly, $H_1$, $H_0$, and $H_2$ are associated with the escalation, stay, and de-escalation actions, respectively. 

To select the boundaries, \citet{liu2015bayesian} assign each hypothesis a prior probability $\pi_{k}=\Pr(H_{k})$, $k=0,1,2$, and choose the escalation boundary $\lambda_e$ and the de-escalation boundary $\lambda_d$ to minimize the local decision error rate. The resulting point solutions are
\begin{equation}\label{eq:boin-boundary}
\lambda_e=\frac{
\log\left(\dfrac{1-\phi_1}{1-\phi}\right)+n_{jt}^{-1}\log\left(\dfrac{\pi_1}{\pi_0}\right)
}{
\log\left[\dfrac{\phi(1-\phi_1)}{\phi_1(1-\phi)}\right]
},
\qquad
\lambda_d=\frac{
\log\left(\dfrac{1-\phi}{1-\phi_2}\right)+n_{jt}^{-1}\log\left(\dfrac{\pi_0}{\pi_2}\right)
}{
\log\left[\dfrac{\phi_2(1-\phi)}{\phi(1-\phi_2)}\right]
}.
\end{equation}
When $\lambda_e<\lambda_d$, the design escalates to dose level $j+1$ if $\widehat p_{jt}\leq\lambda_e$, de-escalates to level $j-1$ if $\widehat p_{jt}>\lambda_d$, and otherwise stays at dose $j$, subject to the
available dose range. For sufficiently imbalanced priors, however, it is possible that $\lambda_d\leq\lambda_e$. In this case, direct comparison of the posterior probabilities of $H_1$ and $H_2$ is additionally required to obtain the decision rule that minimizes the local decision error rate. We describe this general decision rule in detail in Theorem~\ref{thm:cb-decision}.

When the three hypotheses are assigned equal prior probabilities $\pi_{0}=\pi_{1}=\pi_{2}=1/3$, the prior-dependent terms in \eqref{eq:boin-boundary} vanish. Thus $\lambda_e$ and $\lambda_d$ are invariant to both the dose level and $n_{jt}$, and the same pair of boundaries is used throughout the trial. Dose assignment therefore depends only on the toxicity data observed at the current dose. We refer to this conventional equal-prior implementation as the fixed BOIN design hereafter.

\section{Cross-dose borrowing BOIN (CB-BOIN) design}
\label{sec:method}

Under the fixed BOIN design, dose-assignment decisions are based only on the toxicity data at the current dose, without borrowing information across doses. However, data accumulated at other doses within the same trial can also provide useful prior information for the current dose. Previous extensions of BOIN have used informative priors to incorporate external information \citep{li2020historical,zhou2021historical,chen2022map}. Here, we instead use within-trial cross-dose information to adaptively adjust the BOIN decision boundaries through hypothesis prior probabilities.

Specifically, a Bayesian logistic model is used to obtain predictive region probabilities that quantify cross-dose support for the three BOIN hypotheses. We then use a compatibility-based weight to adjust how much information is borrowed based on the agreement between cross-dose predictions and current-dose observations. The resulting weighted predictive prior odds are used to derive adaptive dose-assignment boundaries. This procedure is repeated at each $t$ using all accumulated data. In the following, we fix $t$ for notational convenience.

\subsection{Cross-dose logistic model and data allocation}
\label{subsec:cbboin-model}

With the current dose $j$ at $t$, we construct its prior probabilities using $D_t^{(-j)}$. By default, $D_t^{(-j)}$ consists of the cumulative data from all previously treated dose levels other than $j$, excluding all patients treated at $j$ so far rather than only those in cohort $t$. To improve model stability, we allow a limited exception in which the first cohort at dose $j$ is also included in $D_t^{(-j)}$, but excluded from the local BOIN likelihood. Further details are provided in Remark~\ref{rem:data-allocation} below. This allocation ensures that no observations are used in both prior construction and the local BOIN likelihood. 

Based on $D_t^{(-j)}$, we use a Bayesian logistic model for the dose--toxicity curve,
\begin{equation}\label{eq:logistic}
    \operatorname{logit}(p_d) = \alpha+\beta\cdot d,
    \qquad d=1,\ldots,J,
\end{equation}
with $\beta>0$ to enforce monotonicity. Conditional on $(\alpha,\beta)$, the likelihood based on $D_t^{(-j)}$ is
\begin{equation}\label{eq:crossdose-likelihood}
L_{-j}(\alpha,\beta)=
\prod_{(d,n,y)\in D_t^{(-j)}}
p_d(\alpha,\beta)^y
\left[1-p_d(\alpha,\beta)\right]^{n-y}.
\end{equation}
We assign the Gaussian prior $(\alpha,\beta)^\top\sim \mathcal N_2(\boldsymbol m_0,\boldsymbol V_0) \mid \beta>0$ with prespecified $\boldsymbol m_0$ and $\boldsymbol V_0$. The posterior distribution based on the cross-dose data is therefore
\begin{equation}\label{eq:crossdose-posterior}
    p(\alpha,\beta\mid D_t^{(-j)})\propto
    L_{-j}(\alpha,\beta)\cdot
    \mathcal N_2(\boldsymbol m_0,\boldsymbol V_0)\cdot\mathbb{I}(\beta>0).
\end{equation}

This posterior distribution can be sampled efficiently using P\'olya--Gamma data augmentation \citep{polson2013bayesian}, which introduces one latent variable $\omega_{dt}$ for each treated dose level represented in $D_t^{(-j)}$, and we collect these latent variables in the vector $\boldsymbol\omega_t$. Conditional on the model parameters $(\alpha,\beta)$, these latent variables follow P\'olya--Gamma distributions, whereas conditional on the latent variables, $(\alpha,\beta)$ follow a truncated multivariate normal distribution subject to $\beta>0$. This conditional conjugacy yields a simple and efficient Gibbs sampler without the proposal tuning or accept--reject steps required by Metropolis--Hastings algorithms. More details can be found in the Appendix~S1.1.

Because the cross-dose logistic model may be poorly identified early in the trial, fixed BOIN is used until dose level 3 is first treated, after which CB-BOIN borrowing is activated.

The data-allocation exception in $D_t^{(-j)}$ is described in Remark~\ref{rem:data-allocation}.
\begin{remark}[Data allocation]
\label{rem:data-allocation}
For the first two cohorts at dose $j$, all current-dose observations are used to compute the observed DLT rate for comparison with the decision boundaries. Once three cohorts have been treated at dose $j$, the first cohort is allocated to logistic model fitting, while the remaining current-dose observations are used to compute the observed DLT rate. Thus, with a slight abuse of notation, $D_t^{(-j)}$ refers to the model-fitting data, which comprise observations from all other treated doses and, when applicable, the first cohort at the current dose. $n_{jt}$, $y_{jt}$, and $\widehat p_{jt}=y_{jt}/n_{jt}$ denote the current-dose data used in the local BOIN likelihood after the above allocation, unless otherwise stated. By construction, the model-fitting and local decision datasets are non-overlapping at each interim decision. See Table~\ref{tab:first-cohort-split} for an example of this data-splitting strategy.
\end{remark}

\begin{table}[htbp]
\centering
\caption{Data allocation at the current dose for a cohort size of three.}
\label{tab:first-cohort-split}

\small
\renewcommand{\arraystretch}{1.2}

\begin{tabular}{ccc}
\toprule
Patients at dose $j$ &
Logistic model fitting &
Observed DLT rate \\
\midrule
$3$  & None    & All 3 observations\\
$6$  & None    & All 6 observations\\
$9$  & First 3 observations& Remaining 6 observations\\
$12$ & First 3 observations& Remaining 9 observations\\
\bottomrule
\end{tabular}

\par\smallskip
\begin{minipage}{\textwidth}
\footnotesize
\textit{Note:} This allocation applies after CB-BOIN 
borrowing is activated. All data from other treated 
doses are used for logistic model fitting.
\end{minipage}
\end{table}

Since the data used for model fitting and the local BOIN likelihood are non-overlapping, the predictive distribution from the former can be interpreted as prior information for the latter.

\subsection{Cross-dose predictive evidence}
\label{subsec:cbboin-predictive}

The posterior distribution conditional on $D_t^{(-j)}$ induces a predictive distribution for the toxicity probability at the current dose. The corresponding posterior predictive draws are

\begin{equation}\label{eq:predictive-draw}
    p_{jt}^{(m)}=\operatorname{expit}\left(\alpha^{(m,t)}+\beta^{(m,t)}\cdot j\right), \qquad m=1,\ldots,M,
\end{equation}
where $\{(\alpha^{(m,t)},\beta^{(m,t)},\boldsymbol\omega_t^{(m)})\}_{m=1}^M$ denote the $M$ posterior draws obtained from the P\'olya--Gamma Gibbs sampler. The posterior predictive mean is $\widehat p_{jt}^{\mathrm{pred}}=\frac{1}{M}\sum_{m=1}^M p_{jt}^{(m)}$.

Let $\lambda_e^{(0)}$ and $\lambda_d^{(0)}$ denote the fixed BOIN escalation and de-escalation boundaries, 
\begin{equation}\label{eq:fixed-boundaries}
\lambda_e^{(0)} =
\frac{\log[(1-\phi_1)/(1-\phi)]}
{\log[\phi(1-\phi_1)/\{\phi_1(1-\phi)\}]},
\qquad
\lambda_d^{(0)} =
\frac{\log[(1-\phi)/(1-\phi_2)]}
{\log[\phi_2(1-\phi)/\{\phi(1-\phi_2)\}]},
\end{equation}
obtained from \eqref{eq:boin-boundary} under equal hypothesis prior probabilities. We partition the toxicity probability space into three regions
\begin{equation}\label{eq:predictive-regions}
    \mathcal R_1=\{p_j\leq\lambda_e^{(0)}\}, \qquad
    \mathcal R_0=\{\lambda_e^{(0)}<p_j\leq\lambda_d^{(0)}\}, \qquad
    \mathcal R_2=\{p_j>\lambda_d^{(0)}\}.
\end{equation}
These regions serve as operational classifications of underdosing, on-target, and overdosing toxicity.  We quantify the cross-dose predictive evidence for current-dose toxicity $p_j$ across these regions by
\begin{equation}\label{eq:q-crossdose}
    q_{k,jt}=\Pr\left(p_j\in\mathcal R_k\mid D_t^{(-j)}\right), \qquad k=0,1,2.
\end{equation}

We define the predictive regions using the fixed-BOIN boundaries rather than the hypothesis locations $\phi_1$, $\phi$, and $\phi_2$ because $\lambda_e^{(0)}$ and $\lambda_d^{(0)}$ are equivalently the points at which the Bernoulli Kullback--Leibler divergences to the corresponding adjacent hypothesis locations are equal. Further details are provided in Appendix~S.1.3.

A direct Monte Carlo estimator of $q_{k,jt}$ is the proportion of posterior predictive draws $p_{jt}^{(m)}$ that fall in region $\mathcal R_k$. However, this estimator may be unstable in low-probability regions. With a finite number of predictive draws, it may even be estimated as zero although its true probability is positive. We therefore use a Rao--Blackwellized estimator to reduce Monte Carlo variance without changing the target quantity. 

Specifically, conditional on $\boldsymbol\omega_t^{(m)}$, the full conditional distribution of $(\alpha,\beta)^\top$ under the P\'olya--Gamma augmentation is truncated bivariate normal. For any cutpoint $c\in(0,1)$, define
\begin{equation}\label{eq:rb-tail}
    T_{jt}^{(m)}(c)=
    \frac{\Pr\left(\alpha+\beta j>\operatorname{logit}(c),\beta>0\mid\boldsymbol\omega_t^{(m)},D_t^{(-j)}\right)}
    {\Pr\left(\beta>0\mid\boldsymbol\omega_t^{(m)},D_t^{(-j)}\right)},
\end{equation}
which is the exact conditional probability that $p_j$ exceeds $c$ at Gibbs iteration $m$, rather than Monte Carlo estimate. Both the numerator and denominator in \eqref{eq:rb-tail} can be computed easily from Gaussian distribution functions. Details are given in Appendix~S.1.2.

The predictive region probabilities are then estimated by
\begin{equation}\label{eq:rb-q}
    \widehat q_{1,jt}=\frac{1}{M}\sum_{m=1}^{M}\left[1-T_{jt}^{(m)}\left(\lambda_e^{(0)}\right)\right], \quad
    \widehat q_{0,jt}=1-\widehat q_{1,jt}-\widehat q_{2,jt}, \quad
    \widehat q_{2,jt}=\frac{1}{M}\sum_{m=1}^{M}T_{jt}^{(m)}\left(\lambda_d^{(0)}\right).
\end{equation}
These quantities summarize the prior evidence provided by the other dose levels regarding the location of $p_j$ relative to the three BOIN decision regions.

\subsection{Adaptive borrowing and CB-BOIN boundaries}
\label{subsec:cbboin-borrowing}
The cross-dose prediction may be unreliable when the logistic model is misspecified or when only limited data are available. To avoid excessive cross-dose borrowing in such cases, we use a data-adaptive weight motivated by the SAM prior \citep{Yang2023}, so that more cross-dose information is used when the prediction is more compatible with the current-dose data, and less otherwise.

We assess agreement using current-dose observations that enter the local BOIN likelihood under the data-allocation rule in Remark~\ref{rem:data-allocation}. Specifically, we compare their likelihood under the original and shifted cross-dose predictions. Let $s\in\{0,-,+\}$ denote the original, downward-shifted, and upward-shifted predictions, respectively, and define
\begin{equation}\label{eq:sam-likelihood}
    \ell_{s,jt}=
    \Pr\left(Y_{jt}=y_{jt}\mid n_{jt},
    \widehat p_{jt}^{\mathrm{pred}}+\Delta_s\right),
    \qquad
    \Delta_0=0,\quad
    \Delta_-=-\delta_-,\quad
    \Delta_+=\delta_+,
\end{equation}
where $\delta_-$ and $\delta_+$ are prespecified shifts, and shifted probabilities are clipped to [0,1]. The SAM weight $w_{jt}$ is then defined as
\begin{equation}\label{eq:sam-weight}
A_{jt} = \frac{\ell_{0,jt}}{\max(\ell_{-,jt},\ell_{+,jt})},\qquad
w_{jt}=\frac{A_{jt}}{1+A_{jt}}.
\end{equation}
A larger $w_{jt}$ indicates greater compatibility of original prediction relative to the shifted alternatives and thus stronger borrowing.

Rather than using the SAM mixture prior directly, we temper the cross-dose predictive odds on the log scale to construct the adaptive hypothesis prior probabilities $\widetilde\pi_{k,jt}$. Specifically,
\begin{equation}\label{eq:tempered-odds}
    \log\frac{\widetilde\pi_{k,jt}}{\widetilde\pi_{0,jt}}
    =\log\left(\frac{q_{k,jt}}{q_{0,jt}}\right)^{w_{jt}}
    =(1-w_{jt})\log\frac{1/3}{1/3}
    +w_{jt}\log\frac{q_{k,jt}}{q_{0,jt}},
    \qquad k=1,2.
\end{equation}
The first term represents the equal-prior log odds of fixed BOIN, while the second represents the cross-dose predictive log odds.

Equivalently, the adaptive hypothesis prior probabilities satisfy $\widetilde\pi_{k,jt}\propto q_{k,jt}^{w_{jt}}$, $k=0,1,2$, with normalization over the three hypotheses.

Substituting the adaptive prior probabilities $\widetilde\pi_{k,jt}$ into \eqref{eq:boin-boundary} gives the CB-BOIN boundaries
\begin{equation}\label{eq:adaptive-boundary}
\lambda_{e,jt}=\lambda_e^{(0)}+
\frac{w_{jt}\log (q_{1,jt}/q_{0,jt})}
{n_{jt}\log[\phi(1-\phi_1)/\{\phi_1(1-\phi)\}]},
\quad
\lambda_{d,jt}=\lambda_d^{(0)}-
\frac{w_{jt}\log (q_{2,jt}/q_{0,jt})}
{n_{jt}\log[\phi_2(1-\phi)/\{\phi(1-\phi_2)\}]}.
\end{equation}

Let $\lambda_{e,jt}^{(1)}$ and $\lambda_{d,jt}^{(1)}$ denote the corresponding boundaries under full cross-dose borrowing, obtained by setting $w_{jt}=1$. Then
\begin{equation}\label{eq:weighted-boundaries}
    \lambda_{r,jt}=(1-w_{jt})\lambda_r^{(0)}+w_{jt}\lambda_{r,jt}^{(1)},\qquad
    r\in\{e,d\}.
\end{equation}
Thus, $w_{jt}$ has two equivalent interpretations. On the evidence scale, it tempers the cross-dose predictive log odds. On the decision scale, it moves the adaptive boundary between the fixed BOIN and the fully borrowed boundary. When the cross-dose prediction conflicts with the current-dose data, $w_{jt}$ decreases and the CB-BOIN boundaries move towards fixed BOIN.

\subsection{CB-BOIN dose-assignment rule}
\label{subsec:cbboin-decision}

After cross-dose borrowing is activated as discussed in Section~\ref{subsec:cbboin-model}, the CB-BOIN boundaries in \eqref{eq:adaptive-boundary} are updated after each cohort. Since the adaptive prior probabilities are constructed before dose assignment, we treat them as fixed when deriving the local decision rule. The rule is given below.

\begin{theorem}
\label{thm:cb-decision}
Under 0--1 loss, treating the adaptively constructed hypothesis prior probabilities $\widetilde\pi_{k,jt}$, $k=0,1,2$, as fixed, the decision rule that minimizes the decision error rate selects the hypothesis with the largest posterior probability. The resulting dose-assignment rule is
\begin{enumerate}
    \item If $\lambda_{e,jt}<\lambda_{d,jt}$, escalate if $\widehat p_{jt}\leq\lambda_{e,jt}$, stay if $\lambda_{e,jt}<\widehat p_{jt}\leq\lambda_{d,jt}$, and de-escalate otherwise.
    \item If $\lambda_{e,jt}\geq\lambda_{d,jt}$, escalate if $\widehat p_{jt}\leq\lambda_{12,jt}$ and de-escalate otherwise, where
    \begin{equation}\label{eq:adaptive-lambda12}
    \lambda_{12,jt}=\frac{\log[(1-\phi_1)/(1-\phi_2)] + n_{jt}^{-1}w_{jt}\log(q_{1,jt}/q_{2,jt})
    }{
    \log[\phi_2(1-\phi_1)/\{\phi_1(1-\phi_2)\}]
    }
    \end{equation}
    is the direct $H_1$-versus-$H_2$ boundary.
\end{enumerate}
\end{theorem}
In implementation, $q_{k,jt}$ are replaced by their Rao--Blackwellized estimates $\widehat q_{k,jt}$. When $\lambda_{e,jt}<\lambda_{d,jt}$, the CB-BOIN rule keeps the conventional three-action BOIN structure. When $\lambda_{e,jt}\geq\lambda_{d,jt}$, $H_0$ is never uniquely posterior-optimal, and the decision therefore reduces to comparing $H_1$ with $H_2$. Detailed proof can be found in Appendix~S.1.4.

The CB-BOIN boundaries also preserve the direction of the cross-dose predictive evidence.

\begin{proposition}
\label{prop:directional-monotonicity}
For fixed $n_{jt}>0$ and $w_{jt}\in[0,1]$, the CB-BOIN decision boundaries satisfy
\begin{equation}\label{eq:directional-monotonicity}
\frac{\partial\lambda_{e,jt}}{\partial\log(q_{1,jt}/q_{0,jt})}\geq0,\qquad
\frac{\partial\lambda_{d,jt}}{\partial\log(q_{2,jt}/q_{0,jt})}\leq0,\qquad
\frac{\partial\lambda_{12,jt}}{\partial\log(q_{1,jt}/q_{2,jt})}\geq0,
\end{equation}
where the last one applies when $\lambda_{d,jt}<\lambda_{e,jt}$. Inequalities are strict for $w_{jt}>0$. Additionally, 
\begin{equation}\label{eq:directional-consistency}
q_{1,jt}\leq q_{0,jt}\ \Longrightarrow\ \lambda_{e,jt}\leq\lambda_e^{(0)},\qquad
q_{2,jt}\leq q_{0,jt}\ \Longrightarrow\ \lambda_{d,jt}\geq\lambda_d^{(0)}.
\end{equation}
\end{proposition}

Thus, for a fixed borrowing weight, stronger cross-dose support for the underdosing (overdosing) makes escalation (de-escalation) easier, while unsupported actions are not favored. Detailed proof can be found in the Appendix~S.1.5.The practical implementation is therefore as follows. The trial follows fixed BOIN before dose level 3 is first treated. Thereafter, at each cohort, the logistic model is fitted using $D_t^{(-j)}$, the predictive region probabilities $\widehat q_{k,jt}$ and borrowing weight $w_{jt}$ are updated, and the data-adaptive CB-BOIN boundaries are recalculated from \eqref{eq:adaptive-boundary}. Dose assignment then follows Theorem~\ref{thm:cb-decision}. If escalation is recommended at the highest dose or de-escalation at the lowest dose, the trial stays at the current dose unless an elimination or stopping criterion is met. All other safety, stopping, and final MTD selection procedures follow fixed BOIN, including overdose control, dose elimination, early stopping for excessive toxicity, and MTD selection based on isotonic estimates. Details are provided in Appendix~S.2.1, and the complete CB-BOIN dose-finding algorithm is summarized in Appendix~S.2.2.

\section{Simulation Studies}
\label{sec:experiment}

We conducted simulation studies to compare CB-BOIN with existing BOIN-type designs. We considered $J=5$ dose levels, target DLT $\phi=0.15,0.2,0.25,0.3$, and 16 dose-toxicity scenarios adopted from \citet{YuanEtAl2016}. The detailed true toxicity probabilities of 16 scenarios under $\phi=0.20,0.25,0.30$ are provided in Table~\ref{tab:scenarios}. The corresponding scenarios for $\phi=0.15$ are provided in Appendix~S.3.1. These scenarios, hereafter denoted by S1–S16, were constructed such that the true MTD was located at dose level 1 in S1–S2, level 2 in S3–S6, level 3 in S7–S10, level 4 in S11–S14, and level 5 in S15–S16. These scenarios also cover different toxicity gaps around the MTD. For each scenario, we simulated 10,000 trials.

\begin{table}[!htbp]
\centering
\caption{True toxicity probabilities for the 16 simulation scenarios
under $\phi=0.20,0.25,0.30$. Bold values indicate the true MTD.}
\label{tab:scenarios}

\begingroup
\small
\setlength{\tabcolsep}{3.0pt}
\renewcommand{\arraystretch}{1.0}

\begin{tabular}{@{}cccccc@{\hspace{10pt}}cccccc@{\hspace{10pt}}cccccc@{}}
\toprule
& \multicolumn{5}{c}{$\phi=0.20$}
& & \multicolumn{5}{c}{$\phi=0.25$}
& & \multicolumn{5}{c}{$\phi=0.30$} \\
\cmidrule(lr){2-6}
\cmidrule(lr){8-12}
\cmidrule(l){14-18}

Scenario & 1 & 2 & 3 & 4 & 5 &
Scenario & 1 & 2 & 3 & 4 & 5 &
Scenario & 1 & 2 & 3 & 4 & 5 \\
\midrule

1  & \textbf{.20} & .25 & .35 & .45 & .50 &
1  & \textbf{.25} & .35 & .45 & .60 & .70 &
1  & \textbf{.30} & .40 & .50 & .60 & .70 \\

2  & \textbf{.20} & .30 & .40 & .50 & .60 &
2  & \textbf{.25} & .32 & .40 & .50 & .60 &
2  & \textbf{.30} & .45 & .60 & .70 & .80 \\

3  & .15 & \textbf{.20} & .25 & .35 & .45 &
3  & .20 & \textbf{.25} & .35 & .45 & .60 &
3  & .20 & \textbf{.30} & .40 & .50 & .60 \\

4  & .15 & \textbf{.20} & .30 & .45 & .55 &
4  & .18 & \textbf{.25} & .32 & .40 & .50 &
4  & .20 & \textbf{.30} & .45 & .60 & .70 \\

5  & .10 & \textbf{.20} & .25 & .35 & .45 &
5  & .15 & \textbf{.25} & .35 & .50 & .65 &
5  & .15 & \textbf{.30} & .40 & .50 & .60 \\

6  & .10 & \textbf{.20} & .30 & .40 & .55 &
6  & .13 & \textbf{.25} & .32 & .40 & .50 &
6  & .15 & \textbf{.30} & .45 & .60 & .70 \\

7  & .08 & .15 & \textbf{.20} & .25 & .35 &
7  & .10 & .15 & \textbf{.25} & .30 & .40 &
7  & .12 & .20 & \textbf{.30} & .40 & .50 \\

8  & .08 & .15 & \textbf{.20} & .30 & .45 &
8  & .10 & .18 & \textbf{.25} & .32 & .40 &
8  & .12 & .20 & \textbf{.30} & .45 & .60 \\

9  & .05 & .10 & \textbf{.20} & .25 & .40 &
9  & .10 & .15 & \textbf{.25} & .35 & .50 &
9  & .05 & .15 & \textbf{.30} & .40 & .50 \\

10 & .05 & .10 & \textbf{.20} & .30 & .45 &
10 & .06 & .13 & \textbf{.25} & .32 & .40 &
10 & .05 & .15 & \textbf{.30} & .45 & .60 \\

11 & .05 & .10 & .15 & \textbf{.20} & .25 &
11 & .02 & .10 & .20 & \textbf{.25} & .30 &
11 & .05 & .12 & .20 & \textbf{.30} & .40 \\

12 & .05 & .10 & .15 & \textbf{.20} & .30 &
12 & .02 & .10 & .18 & \textbf{.25} & .32 &
12 & .05 & .12 & .20 & \textbf{.30} & .45 \\

13 & .02 & .06 & .10 & \textbf{.20} & .25 &
13 & .02 & .10 & .20 & \textbf{.25} & .35 &
13 & .02 & .08 & .15 & \textbf{.30} & .40 \\

14 & .02 & .06 & .10 & \textbf{.20} & .30 &
14 & .01 & .07 & .13 & \textbf{.25} & .32 &
14 & .02 & .08 & .15 & \textbf{.30} & .45 \\

15 & .02 & .05 & .07 & .10 & \textbf{.20} &
15 & .01 & .05 & .10 & .15 & \textbf{.25} &
15 & .02 & .10 & .15 & .20 & \textbf{.30} \\

16 & .01 & .06 & .10 & .15 & \textbf{.20} &
16 & .01 & .06 & .12 & .18 & \textbf{.25} &
16 & .01 & .04 & .08 & .15 & \textbf{.30} \\

\bottomrule
\end{tabular}

\endgroup
\end{table}

Patients were enrolled in cohorts of three, starting at the lowest dose, with a maximum sample size of 36. Trials were also stopped early when 12 patients had been treated at a single dose and the dose-assignment rule recommends staying at that dose. For all designs, $\phi_1=0.6\phi, \phi_2=1.4\phi.$ For CB-BOIN, the logistic model was fitted using the centered and scaled dose scores $(d-3)/5$ in place of $d$, which correspond to $(-0.4,-0.2,0,0.2,0.4)$ for $J=5$. Each MCMC fit used 500 burn-in iterations followed by 1000 posterior draws. The tuning parameters $\delta_-$ and $\delta_+$ were both set to 0.05.

We compared CB-BOIN with fixed BOIN, global BOIN \citep{liu2015bayesian}, adaptive BOIN (aBOIN) \citep{li2020historical}, and gBOINS \citep{MuEtAl2021}. We evaluated (i) probability of correct MTD selection (PCS), (ii) overdose risk, defined as the proportion of trials with more than 60\% of patients treated above the MTD, (iii) underdose risk, defined as the proportion of trials with more than 80\% of patients treated below the MTD, and (iv) the proportion of patients treated at the true MTD (MTD allocation).

For each simulation setting, we considered both diffuse and informative priors for the cross-dose logistic model. When little prior information is available, we use diffuse priors, specified as
$\alpha \sim \mathcal N\{\operatorname{logit}(\phi),2.5^2\}$,
independently of
$\beta \sim \mathcal N(3,9^2)$. With the centered doses, the prior for $\alpha$ centers the toxicity probability at the middle dose around the target $\phi$. The prior mean for $\beta$ and the prior variances are chosen to place little prior preference on the MTD location. For the informative prior setting, prior mean was obtained by least-squares regression of the logit-transformed true toxicity probabilities on the centered and scaled dose scores, with a positive slope. Both prior variances were set to $0.5^2$.

\begin{figure}[htbp]

\centering{
\includegraphics[width=0.8\linewidth]{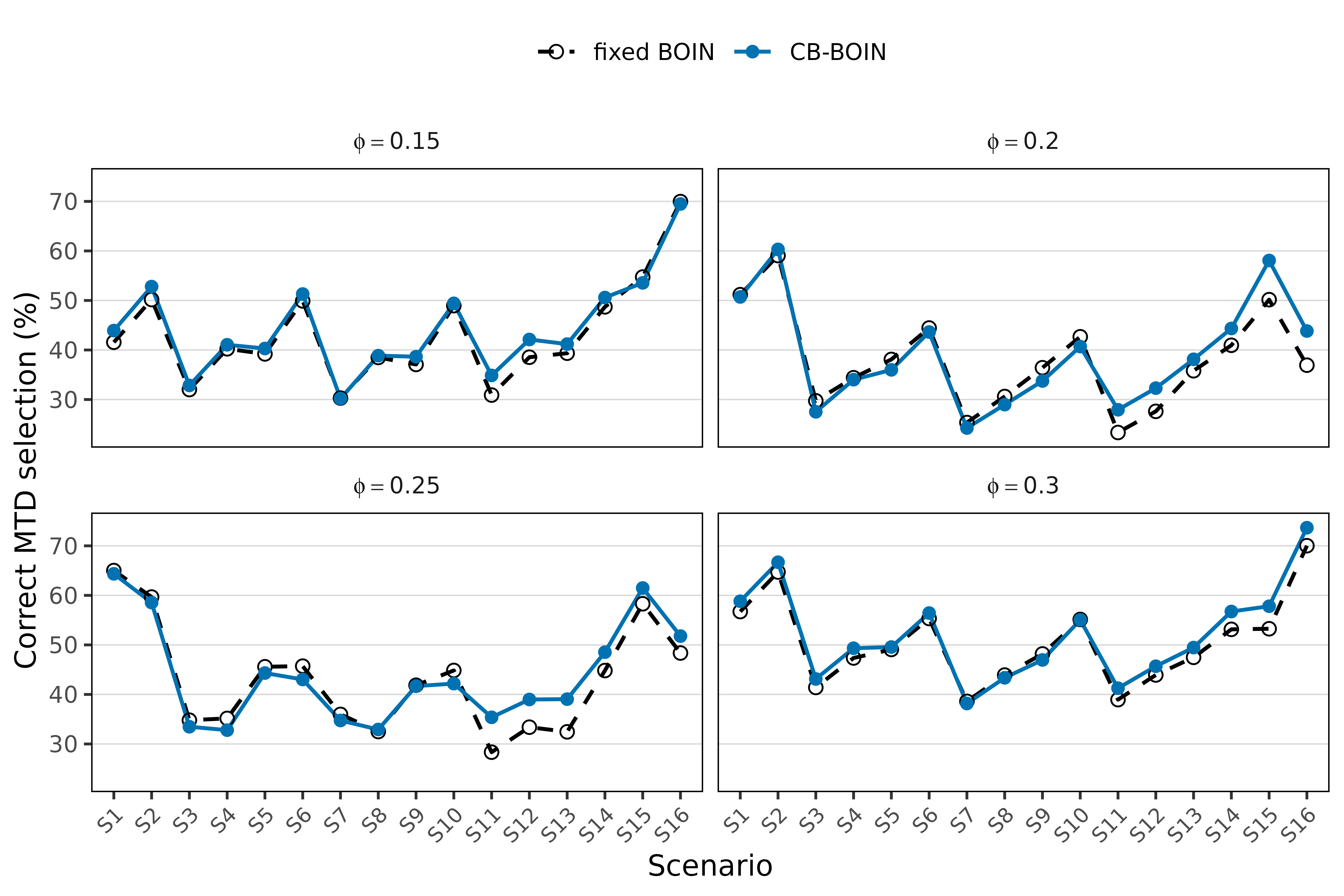}
}
\caption{\label{fig:pcs_diffuse}Probability of correct MTD selection (PCS) for CB-BOIN and fixed BOIN across 16 dose--toxicity scenarios under the diffuse prior. Results are based on 10,000 simulated trials for each scenario.}
\end{figure}

\begin{figure}[htbp]

\centering{
\includegraphics[width=0.8\linewidth]{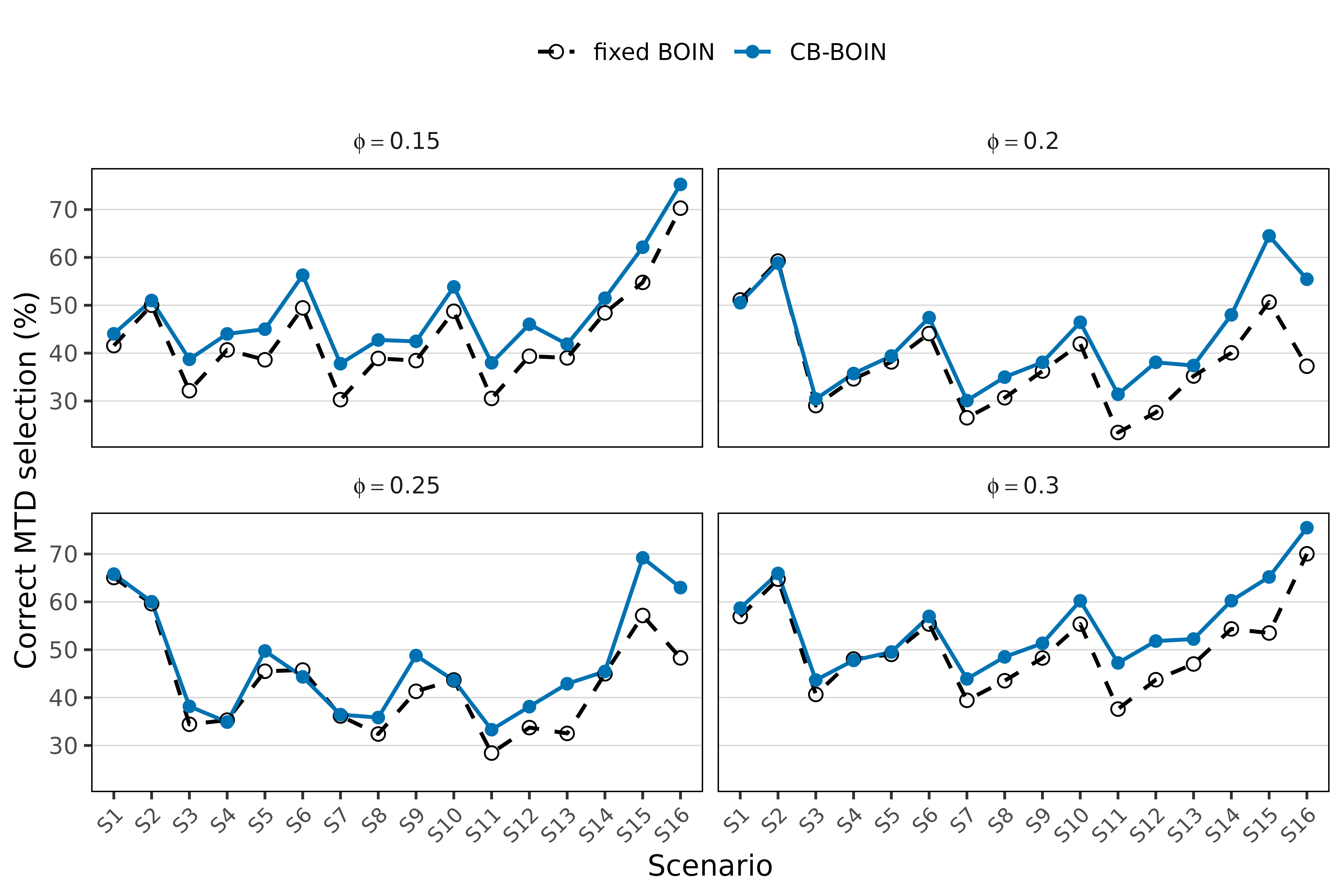}
}
\caption{\label{fig:pcs_info}Probability of correct MTD selection (PCS) for CB-BOIN and fixed BOIN across 16 dose--toxicity scenarios under the informative prior. Results are based on 10,000 simulated trials for each scenario.}
\end{figure}

Figure~\ref{fig:pcs_diffuse} shows that CB-BOIN improved PCS in several scenarios even under the diffuse prior, with larger improvements when the true MTD was at higher doses. These were also settings in which fixed BOIN tended to have low PCS, so there was greater benefit from improved dose identification. For example, at $\phi=0.25$, PCS in Scenario 13 increased from 31\% with fixed BOIN to 40\% with CB-BOIN. Across the remaining scenarios, CB-BOIN performed similarly to or slightly better than fixed BOIN, with occasional losses generally limited to 2--3\%. Under the informative prior (Figure~\ref{fig:pcs_info}), the same overall pattern was observed, but the improvements were generally larger. CB-BOIN achieved higher PCS than fixed BOIN in almost all scenarios, with gains of about 15\% in several settings with a higher-dose MTD. This suggests that reliable prior information can further enhance the benefit of cross-dose borrowing.

Across both prior settings, gains were generally larger when doses below true MTD were close to the target. In such settings, the current-dose data provide limited separation between the underdosing and on-target regions, making fixed BOIN decisions more uncertain. Cross-dose information can then help support escalation when the overall toxicity pattern indicates that the current dose is below target. Thus, borrowing is most useful when local evidence is ambiguous but the overall dose--toxicity pattern provides clear directional information.

However, the advantage of CB-BOIN was less evident when the true MTD was dose 1 or 2. In these settings, the trial typically visited fewer dose levels, and borrowing might not even have been activated before the trial stopped. CB-BOIN therefore had little opportunity to improve upon fixed BOIN. With less cross-dose information, the logistic fit may also be less reliable. The SAM-based borrowing weight $w_{jt}$ limits the influence of such predictions when they conflict with the current-dose data, and helped limit performance loss from unreliable cross-dose information. In contrast, a higher true MTD allows more doses to be explored and provides more cross-dose information. This suggests that the benefit of CB-BOIN may be even greater with more dose levels.

\begin{figure}[htbp]
\centering
\includegraphics[width=0.8\linewidth,trim=0 7 0 14,clip]{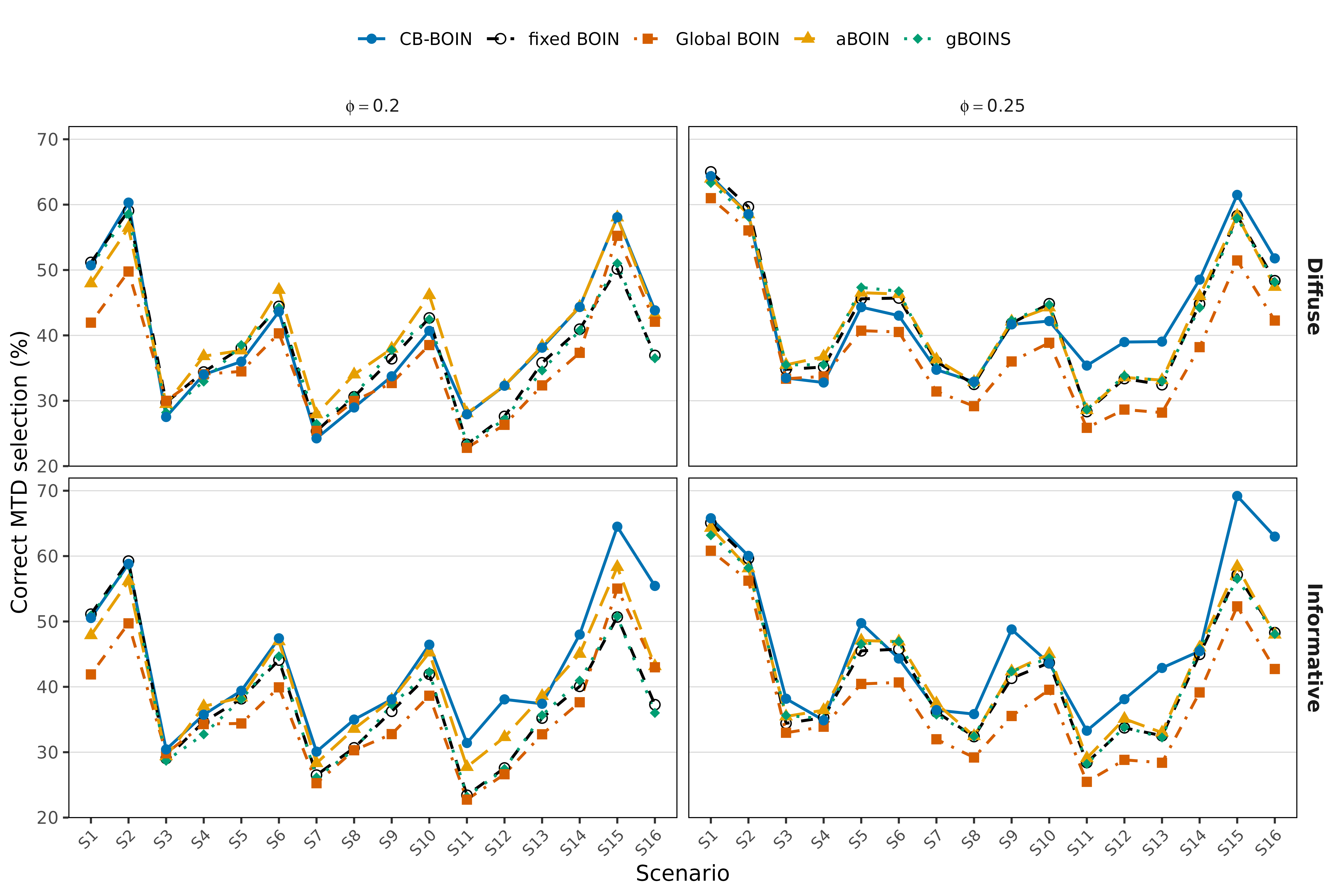}
\caption{
PCS across 16 scenarios ($\phi=0.2, 0.25$) for CB-BOIN (blue circles, solid lines) and competing designs (dashed lines): fixed BOIN (black open circles), global BOIN (orange squares), aBOIN (gold triangles), and gBOINS (green diamonds). Top: diffuse prior; bottom: informative prior.
}
\label{fig:pcs_all_methods}
\end{figure}

For clarity, the analysis above focused on the comparison between CB-BOIN and fixed BOIN. Figure~\ref{fig:pcs_all_methods} extends the PCS comparison to all methods for $\phi=0.2$ and $0.25$. Under the diffuse prior, aBOIN achieved the highest PCS when the true MTD was at dose 3, whereas CB-BOIN performed best when the MTD was at dose 4 or higher, with substantial improvements over all competing designs at $\phi=0.25$. Under the informative prior, CB-BOIN achieved the highest PCS in nearly all scenarios. Results for $\phi=0.15$ and $0.30$ are provided in Appendix Figures S.1.

\begin{figure}[htbp]
\centering{
\includegraphics[width=0.8\linewidth,trim=0 7 0 15,clip]{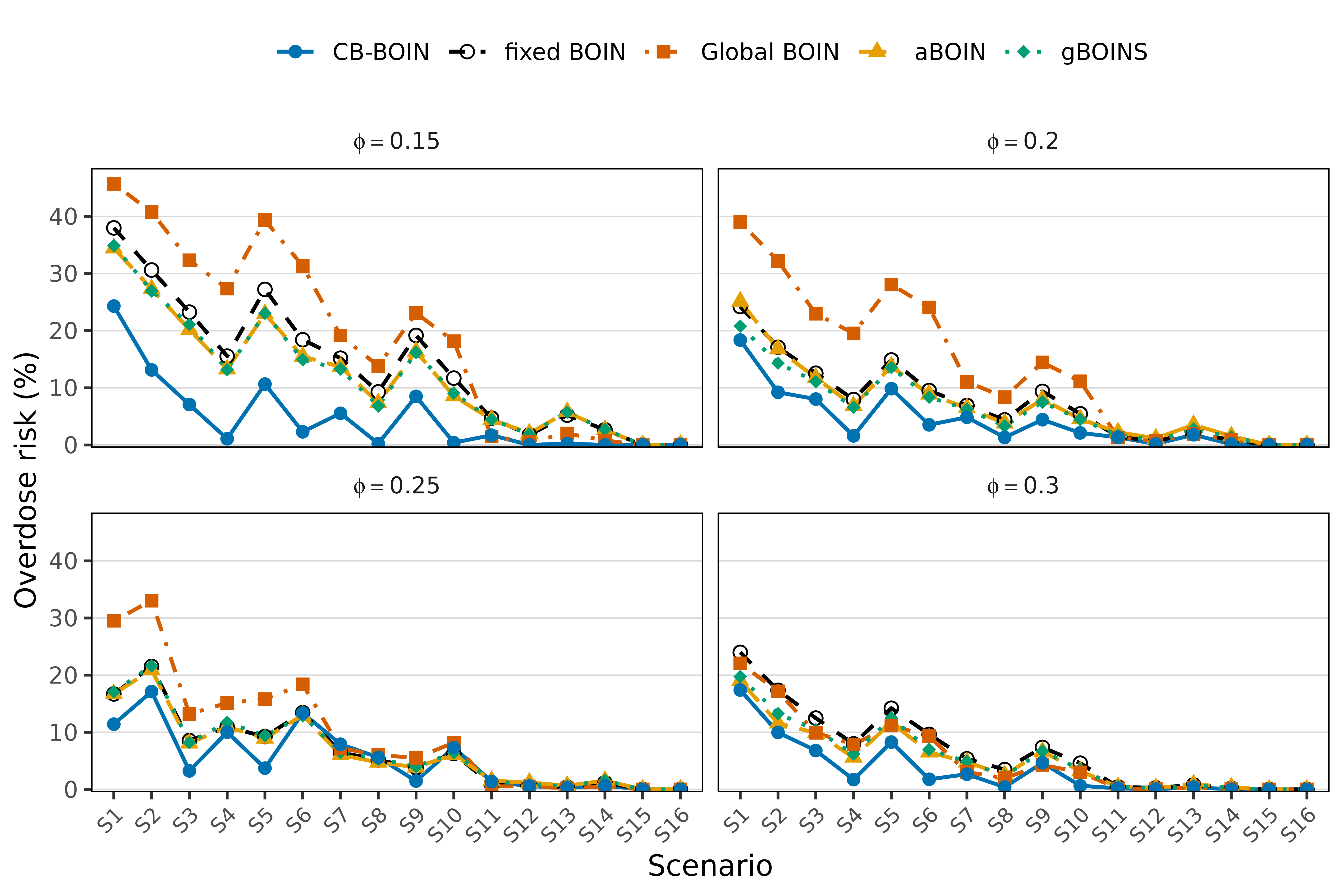}
}
\caption{\label{fig:overdose_info}Overdose risk for CB-BOIN (blue circles, solid lines) and competing designs (dashed lines): fixed BOIN (black open circles), global BOIN (orange squares), aBOIN (gold triangles), and gBOINS (green diamonds), across 16 dose--toxicity scenarios under the informative prior.}
\end{figure}

Figure~\ref{fig:overdose_info} shows overdose risk under informative prior for all methods. CB-BOIN generally achieved the lowest risk, with substantial reductions relative to the competing designs in most scenarios. When the true MTD was dose 4, overdose risk reached 0 in most scenarios. The largest reduction relative to fixed BOIN was from 38\% to 24\%. Reduction was larger when doses above true MTD had toxicity well above $\phi$. This increased $q_{2,jt}/q_{0,jt}$ and lowered the de-escalation boundary. The CB-BOIN design thus moved away from overly toxic doses more quickly. Under the diffuse prior, as shown in Appendix Figure~S.2, CB-BOIN, fixed BOIN, aBOIN, and gBOINS showed similar overdose risk. At $\phi=0.25$, CB-BOIN had a slightly higher overdose risk (within 3--5\%), while global BOIN generally had the highest overdose risk. CB-BOIN also achieved the lowest underdose risk across methods under both priors. Compared with fixed BOIN, it reduced underdose risk across all scenarios, with reductions of up to 30\% and 12\% under the informative and diffuse priors. These findings suggest that cross-dose borrowing can improve dose allocation beyond MTD selection, and this improvement is also clinically important. Full underdose results are provided in the Appendix Figure~S.3 and Figure~S.4.

We also compared the proportion of patients treated at the true MTD across the different designs. As shown in Appendix Figures~S.5 and Figure~S.6, MTD allocation under the diffuse prior was broadly similar across the designs. Under the informative prior, CB-BOIN generally allocated a higher proportion of patients to the true MTD, particularly in scenarios S11--S16, where the true MTD was at dose 4 or 5. These results are similar to the PCS findings. With reliable prior information, CB-BOIN can improve not only final MTD identification but also allocation of patients to the target dose during the trial.

\section{Discussion}
\label{sec:discussion}

We developed CB-BOIN, a cross-dose borrowing extension of BOIN that adapts dose-escalation and de-escalation boundaries by borrowing toxicity information across doses. The design retains the fixed underdosing, on-target and overdosing reference states of conventional BOIN, but adapts their prior weights using a cross-dose dose--toxicity model. Agreement-based tempering limits borrowing when cross-dose prediction conflicts with current-dose observations. This approach therefore allows cross-dose information sharing while preserving an explicit and interpretable BOIN-based decision rule.

The simulations suggest that cross-dose borrowing is most beneficial when local evidence is ambiguous but the overall dose–toxicity pattern provides clear directional information. Under the diffuse prior, CB-BOIN generally matched or outperformed fixed BOIN, with the largest gains in correct MTD selection at higher dose levels. Under the informative prior, these gains were larger, with substantial reductions in overdose and underdose risks in several scenarios. Benefits were smaller when the true MTD was at dose 1 or 2, as fewer dose levels were visited and borrowing was activated less frequently. Overall, CB-BOIN's performance depends on both the reliability of the prior information and whether sufficient cross-dose information accumulates during the trial. We also examined model-based designs by evaluating continual reassessment method (CRM) using the same Bayesian logistic dose--toxicity model. Although CRM achieved higher MTD selection accuracy in some scenarios, it substantially increased the risks of overdosing and underdosing, consistent with previous findings \citep{liu2015bayesian}. These findings suggest that CB-BOIN offers a favorable balance between efficiency and safety by incorporating cross-dose information within a model-assisted framework.

CB-BOIN differs from aBOIN and gBOINS in the source of information driving adaptation. In these designs, decision intervals narrow as the current-dose sample size increases \citep{li2020historical,MuEtAl2021}. The benefits of these shrinking boundaries are mainly seen with very large sample sizes, whereas CB-BOIN can improve performance with sample sizes typical of phase I trials. Other extensions incorporate information available before the trial through historical toxicity data, informative priors or meta-analytic-predictive distributions \citep{zhou2021historical,chen2022map}. Although these approaches can improve efficiency when local or external evidence is sufficient and reliable, they may be sensitive to inaccurate or incompatible prior information. CB-BOIN instead uses information generated within the ongoing trial and controls its influence according to its agreement with local observations.

In practice, we recommend informative priors for the cross-dose logistic model parameter when reliable dose–toxicity information is available. Such information may arise from relevant previous clinical studies, PK or PD evidence, nonclinical toxicity studies, or structured expert elicitation. Preclinical information has previously been incorporated into phase I dose-finding designs through robust mixture and hierarchical priors that reduce borrowing under animal–human data conflict \citep{ZhengHampson2020,ZhengHampsonWandel2020}. More generally, informative priors should be prespecified, justified and assessed through operating-characteristic simulations covering plausible prior--data conflict \citep{FDA2026Bayesian}. For CB-BOIN, sensitivity analyses should examine the prior mean and variance, lead-in rule and predictive-agreement specification. When reliable prior information is unavailable, the diffuse-prior implementation remains a reasonable alternative and was competitive with the existing BOIN-type designs in our simulations.

An important direction for future work is to extend CB-BOIN beyond DLT outcomes. An important direction for future work is to extend CB-BOIN beyond DLT outcomes. Additional information, such as efficacy, PK, PD and biomarker data, could be incorporated through extended or joint models to inform the predictive probabilities $q_{k,jt}$ or the borrowing weight $w_{jt}$. Related developments, such as BOIN-ET, have shown the potential to incorporate both efficacy and toxicity into BOIN-based dose-finding decisions \citep{TakedaEtAl2018}. Another possible extension is to incorporate predictions from digital twins or other validated virtual-patient models, with their influence controlled by agreement with observed trial data. These extensions may become increasingly relevant as clinical trials move toward more timely data collection and decision-making. Recent FDA initiatives on real-time clinical trials further highlight this direction \citep{FDA2026RTCT}. However, integrating additional information would require careful consideration of its reliability, timing and consistency with observed trial outcomes.

In conclusion, CB-BOIN allows for calibrated borrowing of within-trial cross-dose toxicity information to adapt BOIN decisions, while preserving interpretable reference states and the operational structure of fixed BOIN. Our results support further evaluation of CB-BOIN, particularly in trials with multiple dose levels and sufficient cross-dose information, with attention to robustness against working-model and prior assumptions.

\section*{Supplementary Material}

\noindent\textbf{supplementary\_material.pdf}
Supplementary methods, simulation results, figures, and tables.

\noindent\textbf{CB\_BOIN.R}
R code for implementing the proposed methods and reproducing the simulation results.

\subsection*{Supplementary Figure Legends}

\noindent\textbf{Figure S.1}
PCS across 16 scenarios ($\phi=0.15, 0.30$) for CB-BOIN (blue circles, solid lines) and competing designs (dashed lines): fixed BOIN (black open circles), global BOIN (orange squares), aBOIN (gold triangles), and gBOINS (green diamonds). Top: diffuse prior; bottom: informative prior.

\noindent\textbf{Figure S.2}
Overdose risk for CB-BOIN (blue circles, solid lines) and competing designs (dashed lines): fixed BOIN (black open circles), global BOIN (orange squares), aBOIN (gold triangles), and gBOINS (green diamonds), across 16 dose--toxicity scenarios under the diffuse prior.

\noindent\textbf{Figure S.3}
Underdose risk for CB-BOIN (blue circles, solid lines) and competing designs (dashed lines): fixed BOIN (black open circles), global BOIN (orange squares), aBOIN (gold triangles), and gBOINS (green diamonds), across 16 dose--toxicity scenarios under the diffuse prior.

\noindent\textbf{Figure S.4}
Underdose risk for CB-BOIN (blue circles, solid lines) and competing designs (dashed lines): fixed BOIN (black open circles), global BOIN (orange squares), aBOIN (gold triangles), and gBOINS (green diamonds), across 16 dose--toxicity scenarios under the informative prior.

\noindent\textbf{Figure S.5}
Proportion of patients treated at the true MTD for CB-BOIN (blue circles, solid lines) and competing designs (dashed lines): fixed BOIN (black open circles), global BOIN (orange squares), aBOIN (gold triangles), and gBOINS (green diamonds), across 16 dose--toxicity scenarios under the diffuse prior.

\noindent\textbf{Figure S.6}
Proportion of patients treated at the true MTD for CB-BOIN (blue circles, solid lines) and competing designs (dashed lines): fixed BOIN (black open circles), global BOIN (orange squares), aBOIN (gold triangles), and gBOINS (green diamonds), across 16 dose--toxicity scenarios under the informative prior.

\section*{Funding}
The authors have nothing to report. 

\section*{Ethics Statement}
The authors have nothing to report. 

\section*{Consent}
The authors have nothing to report. 

\section*{Conflicts of Interest}
The authors declare no conflicts of interest. 

\section*{Data availability}
No data was used for the research described in the article. 

\bibliographystyle{plainnat}
\bibliography{bibliography}

\end{document}



\if1\anon
{
  \title{\bf Data-Adaptive Decision Boundaries for Bayesian Optimal Interval Dose-Finding Designs}
  \author{
  Shuo Wang\textsuperscript{1,*},
  Harry Saxton\textsuperscript{2},
  Yue Wang\textsuperscript{3},
  Kentaro Takeda\textsuperscript{3} \\[0.5em]
  \small \textsuperscript{1}Department of Statistical Science, Duke University, Durham, NC, USA\\
  \small \textsuperscript{2}Quantitative Sciences \& Evidence Generation, Astellas Pharma Europe Ltd., Addlestone, UK\\
  \small \textsuperscript{3}Quantitative Sciences \& Evidence Generation, Astellas Pharma Global Development Inc., Northbrook, IL, USA\\[1ex]
  \small \textsuperscript{*}Correspondence: Shuo Wang, 
    Department of Statistical Science, Duke University, 
    Durham, NC 27708, USA\\
    \small Email: \href{mailto:sw532@duke.edu}{sw532@duke.edu}\\[0.5em]
  \small Co-author emails: 
  \href{mailto:harry.saxton@astellas.com}{harry.saxton@astellas.com};
  \href{mailto:annie.wang@astellas.com}{annie.wang@astellas.com};
  \href{mailto:kentaro.takeda@astellas.com}{kentaro.takeda@astellas.com}
    }

  \date{}

  \maketitle
} \fi

\if0\anon
{
  \bigskip
  \bigskip
  \bigskip
  \begin{center}
    {\LARGE\bf Supplementary Material for ``Data-Adaptive Decision Boundaries for Bayesian Optimal Interval Dose-Finding Designs''}
\end{center}
  \medskip
} \fi

\section{Computational and Theoretical Details}
\label{app:technical}

\subsection{P\'olya--Gamma posterior sampling}
\label{app:pg}

This subsection describes the posterior computation for the cross-dose logistic model introduced in Section 3.1 of the main text.

Let $\boldsymbol\theta=(\alpha,\beta)^\top$, $\boldsymbol z_d=(1,x_d)^\top$, and $\eta_d=\boldsymbol z_d^\top\boldsymbol\theta$, where $x_d$ denotes the dose score used in the logistic model. The dose score can be specified as either $x_d=d$, as in Equation (2) of the main text, or the centered and
scaled form $x_d=(d-3)/5$, as in the simulation studies with $J=5$. Throughout this subsection, $n_{dt}$ and $y_{dt}$ refer to the observations allocated to model fitting under the data-allocation rule in Remark~3.1.

For each dose $d$ represented in the model-fitting dataset $D_t^{(-j)}$, define $\kappa_d=y_{dt}-\frac{n_{dt}}{2}$. Since $p_d=\operatorname{expit}(\eta_d)=\exp(\eta_d)/\{1+\exp(\eta_d)\}$, using P\'olya--Gamma data augmentation, the binomial likelihood for the data at dose $d$ is proportional to
\begin{equation}
\frac{\exp(y_{dt}\eta_d)}{{1+\exp(\eta_d)}^{n_{dt}}}
\propto
\exp(\kappa_d\eta_d)\int_0^\infty
\exp\left(-\frac{\omega_d\eta_d^2}{2}\right)
p_{\operatorname{PG}}(\omega_d\mid n_{dt},0)d\omega_d.
\label{eq:app-pg-identity}
\end{equation}
Introducing one latent variable $\omega_d$ for each dose represented in $D_t^{(-j)}$, the exponential tilting property of the P\'olya--Gamma distribution gives
\begin{equation}
\omega_d\mid\boldsymbol\theta,D_t^{(-j)}
\sim \operatorname{PG}(n_{dt},\eta_d).
\label{eq:app-pg-omega}
\end{equation}
Let $\boldsymbol X$ contain the corresponding row vectors $\boldsymbol z_d^\top$, $\boldsymbol\Omega=\operatorname{diag}(\omega_d)$, and $\boldsymbol\kappa=(\kappa_d)^\top$. Conditional on $\boldsymbol\omega$, the augmented log-likelihood for $\boldsymbol\theta$ is
\begin{equation}
-\frac{1}{2}\boldsymbol\theta^\top\boldsymbol X^\top\boldsymbol\Omega\boldsymbol X\boldsymbol\theta+\boldsymbol\theta^\top\boldsymbol X^\top\boldsymbol\kappa+\text{constant},
\label{eq:app-pg-quadratic}
\end{equation}
which is quadratic in $\boldsymbol\theta$. Combining this expression with the Gaussian prior gives the full conditional distribution
\begin{equation}
\boldsymbol\theta\mid\boldsymbol\omega,D_t^{(-j)}
\sim \mathcal N_2(\boldsymbol m,\boldsymbol V)\mid\beta>0,
\label{eq:app-pg-normal}
\end{equation}
where
\begin{equation}
\boldsymbol V=(\boldsymbol V_0^{-1}+\boldsymbol X^\top\boldsymbol\Omega\boldsymbol X)^{-1},
\qquad
\boldsymbol m=\boldsymbol V(\boldsymbol V_0^{-1}\boldsymbol m_0+\boldsymbol X^\top\boldsymbol\kappa).
\label{eq:app-pg-parameters}
\end{equation}

Starting from a value satisfying $\beta>0$, each Gibbs iteration consists of two steps:
\begin{enumerate}
\item Independently sample $\omega_d\sim\operatorname{PG}(n_{dt},\boldsymbol z_d^\top\boldsymbol\theta)$ for all doses represented in $D_t^{(-j)}$.
\item Compute $\boldsymbol V$ and $\boldsymbol m$, and sample $\boldsymbol\theta\sim\mathcal N_2(\boldsymbol m,\boldsymbol V)\mid\beta>0$.
\end{enumerate}
After burn-in, the retained posterior draws are used to obtain the current-dose predictive draws $p_{jt}^{(m)}$ through Equation (5) in the main text.

\subsection{Rao--Blackwellized predictive region probabilities}
\label{app:rb}

This subsection explains why Rao--Blackwellization is used and how the corresponding estimator is derived.

The predictive region probabilities in Equation~(8) of the main text can be estimated directly by counting the posterior predictive draws that fall in each region. For example, $q_{2,jt}$ can be estimated by $\frac{1}{M}\sum_{m=1}^M \mathds{1}\{p_{jt}^{(m)}>\lambda_d^{(0)}\}$. However, this estimator can be unstable for low-probability regions and may produce zero estimates with a finite number of draws. This is particularly problematic for CB-BOIN because zero estimates can make the log predictive odds $\log(q_{1,jt}/q_{0,jt})$ and $\log(q_{2,jt}/q_{0,jt})$ undefined.

Rao--Blackwellization addresses this issue by replacing the indicator with its conditional expectation. Under the P\'olya--Gamma augmentation, the conditional distribution of $\boldsymbol\theta=(\alpha,\beta)^\top$ given $\boldsymbol\omega_t^{(m)}$ is the truncated bivariate normal distribution in \eqref{eq:app-pg-normal}. For any $c\in(0,1)$, let $x_j$ denote the dose score at the current dose, as defined in Appendix~\ref{app:pg}, and define
\begin{equation}\label{eq:app-rb-tail}
T_{jt}^{(m)}(c)=
\frac{\Pr\left(\alpha+\beta x_j>\operatorname{logit}(c),\beta>0\mid\boldsymbol\omega_t^{(m)},D_t^{(-j)}\right)}
{\Pr\left(\beta>0\mid\boldsymbol\omega_t^{(m)},D_t^{(-j)}\right)}.
\end{equation}
This gives the conditional probability that $p_j>c$, given $\boldsymbol\omega_t^{(m)}$ and $D_t^{(-j)}$, under the constraint $\beta>0$. To evaluate it, define
\begin{equation}
\boldsymbol B_j=
\begin{pmatrix}
1 & x_j\\
0 & 1
\end{pmatrix}.
\end{equation}
Before truncation, $(\alpha+\beta x_j,\beta)^\top$ follows a bivariate normal distribution with mean $\boldsymbol B_j\boldsymbol m$ and covariance $\boldsymbol B_j\boldsymbol V\boldsymbol B_j^\top$, where $\boldsymbol m$ and $\boldsymbol V$ are the conditional Gaussian parameters in \eqref{eq:app-pg-normal}. The numerator in \eqref{eq:app-rb-tail} is therefore a bivariate normal tail probability, while the denominator is a univariate normal tail probability.

The Rao--Blackwellized estimators are
\begin{equation}\label{eq:app-rb-q}
\widehat q_{1,jt}=\frac{1}{M}\sum_{m=1}^{M}\left[1-T_{jt}^{(m)}\left(\lambda_e^{(0)}\right)\right], \quad
\widehat q_{0,jt}=1-\widehat q_{1,jt}-\widehat q_{2,jt}, \quad
\widehat q_{2,jt}=\frac{1}{M}\sum_{m=1}^{M}T_{jt}^{(m)}\left(\lambda_d^{(0)}\right).
\end{equation}
By replacing binary indicators with conditional probabilities, Rao--Blackwellization preserves the target probabilities while reducing Monte Carlo variance. It also avoids artificial zero estimates for nonempty predictive regions and improves the numerical stability of the adaptive BOIN boundaries.

\subsection{Fixed BOIN boundaries as KL-indifference points}
\label{app:kl}

The fixed BOIN boundaries are used to define the predictive regions in Equation (7) of the main text, because they identify where the preferred hypothesis changes under the conventional equal-prior BOIN rule.

Consider two adjacent BOIN hypotheses with toxicity probabilities $a<b$. For an observed toxicity rate $r=y/n$, the per-patient log-likelihood ratio is
\begin{equation}
r\log\frac{a}{b}+(1-r)\log\frac{1-a}{1-b},
\end{equation}
which also equals to $\operatorname{KL}(r\|b)-\operatorname{KL}(r\|a).$

Under the equal prior probabilities of fixed BOIN, these two hypotheses have equal posterior probabilities when
\begin{equation}
r^\star(a,b)=
\frac{\log\{(1-a)/(1-b)\}}
{\log\{b(1-a)/[a(1-b)]\}}.
\label{eq:app-kl-crossing}
\end{equation}
This is also the point at which the two Bernoulli models have equal KL divergence from $r$. Applying this result to the adjacent BOIN hypotheses gives
\begin{equation}
r^\star(\phi_1,\phi)=\lambda_e^{(0)},
\qquad
r^\star(\phi,\phi_2)=\lambda_d^{(0)}.
\end{equation}

Unlike the hypothesis locations $\phi_1$, $\phi$, and $\phi_2$, which represent the three toxicity states, the boundaries identify where the preferred decision changes. Using them to define the predictive regions therefore aligns the cross-dose predictive evidence with the fixed BOIN decision rule.

\subsection{Proof of Theorem~3.1}
\label{app:proof-decision}

This subsection provides the proof of Theorem~3.1 in the main text, which gives the CB-BOIN dose-assignment rule.

\begin{proof}
Let $a_k$ denote the action associated with $H_k$, where $a_1$, $a_0$, and $a_2$ correspond to escalation, staying, and de-escalation, respectively. Under 0--1 loss, the posterior expected loss of action $a_k$ is $1-\Pr(H_k\mid D_{jt})$. Thus, minimizing the posterior decision error is equivalent to selecting the hypothesis with the largest posterior probability.

Write $n=n_{jt}$, $r=\widehat p_{jt}$, and $\phi_0=\phi$. Treating the adaptive prior probabilities $\widetilde\pi_{k,jt}$ as fixed, the log posterior scores, up to a common constant, are
\begin{equation}
L_k(r)=\log\widetilde\pi_{k,jt}+n\{r\log\phi_k+(1-r)\log(1-\phi_k)\},\quad k=0,1,2.
\end{equation}
Define $C_e=\log[\phi(1-\phi_1)/\{\phi_1(1-\phi)\}]>0$ and $C_d=\log[\phi_2(1-\phi)/\{\phi(1-\phi_2)\}]>0$. Using the tempered predictive prior odds $\log(\widetilde\pi_{1,jt}/\widetilde\pi_{2,jt})=w_{jt}\log(q_{1,jt}/q_{2,jt})$, solving $L_1(r)=L_2(r)$ gives
\begin{equation}
\lambda_{12,jt}=\frac{\log[(1-\phi_1)/(1-\phi_2)]+n^{-1}w_{jt}\log(q_{1,jt}/q_{2,jt})}{\log[\phi_2(1-\phi_1)/\{\phi_1(1-\phi_2)\}]}.
\end{equation}
The pairwise comparisons then give
\begin{equation}
\begin{aligned}
L_1(r)-L_0(r)&=nC_e(\lambda_{e,jt}-r)\\
L_0(r)-L_2(r)&=nC_d(\lambda_{d,jt}-r)\\
L_1(r)-L_2(r)&=n(C_e+C_d)(\lambda_{12,jt}-r).
\end{aligned}
\label{eq:app-score-differences}
\end{equation}
Here, $\lambda_{e,jt}$ and $\lambda_{d,jt}$ are given in Equation (14) of the main text. Since $L_1-L_2=(L_1-L_0)+(L_0-L_2)$, we have
\begin{equation}
\lambda_{12,jt}=\frac{C_e\lambda_{e,jt}+C_d\lambda_{d,jt}}{C_e+C_d}.
\label{eq:app-lambda-weighted}
\end{equation}
Since $C_e,C_d>0$, $\lambda_{12,jt}$ lies between $\lambda_{e,jt}$ and $\lambda_{d,jt}$.

If $\lambda_{e,jt}<\lambda_{d,jt}$, then $\lambda_{e,jt}<\lambda_{12,jt}<\lambda_{d,jt}$. The pairwise comparisons show that $L_1$ is maximal when $r\leq\lambda_{e,jt}$, $L_0$ is maximal when $\lambda_{e,jt}<r\leq\lambda_{d,jt}$, and $L_2$ is maximal when $r>\lambda_{d,jt}$. This gives the three-action rule.

If $\lambda_{e,jt}\geq\lambda_{d,jt}$, then $\lambda_{d,jt}\leq\lambda_{12,jt}\leq\lambda_{e,jt}$. Consequently, $L_1$ is maximal for $r\leq\lambda_{12,jt}$ and $L_2$ for $r>\lambda_{12,jt}$, while $L_0$ is never uniquely maximal. This gives the two-action rule for $\lambda_{e,jt}\geq\lambda_{d,jt}$ and completes the proof.
\end{proof}

\subsection{Proof of Proposition~3.2}
\label{app:proof-monotonicity}

This subsection verifies the directional behavior of the adaptive boundaries.

\begin{proof}
Let $n=n_{jt}$ and recall the positive constants $C_e$ and $C_d$ defined in the proof of Theorem~3.1. For fixed $n$ and $w_{jt}$, differentiating Equation (14) and Equation (16) gives
\begin{equation}
\frac{\partial\lambda_{e,jt}}{\partial\log(q_{1,jt}/q_{0,jt})}=\frac{w_{jt}}{nC_e}, \qquad
\frac{\partial\lambda_{d,jt}}{\partial\log(q_{2,jt}/q_{0,jt})}=-\frac{w_{jt}}{nC_d}, \qquad
\frac{\partial\lambda_{12,jt}}{\partial\log(q_{1,jt}/q_{2,jt})}=\frac{w_{jt}}{n(C_e+C_d)}.
\end{equation}
Since $w_{jt}\geq0$ and all denominators are positive, the first and third derivatives are nonnegative, while the second is nonpositive. These inequalities are strict when $w_{jt}>0$.

Furthermore, from Equation (14), we have
\begin{equation}
\lambda_{e,jt}-\lambda_e^{(0)}=\frac{w_{jt}}{nC_e}\log\frac{q_{1,jt}}{q_{0,jt}},\qquad
\lambda_{d,jt}-\lambda_d^{(0)}=-\frac{w_{jt}}{nC_d}\log\frac{q_{2,jt}}{q_{0,jt}}.
\end{equation}
Therefore, $q_{1,jt}\leq q_{0,jt}$ implies $\lambda_{e,jt}\leq\lambda_e^{(0)}$, and $q_{2,jt}\leq q_{0,jt}$ implies $\lambda_{d,jt}\geq\lambda_d^{(0)}$.
\end{proof}

\section{Implementation details of CB-BOIN}
\subsection{Safety Rules, Early Stopping, and Final MTD Selection}
\label{app:cbboin-safety}

CB-BOIN follows the fixed BOIN procedures for dose elimination, early stopping, and final MTD selection. These procedures use all accumulated dose--toxicity observations without data splitting.

For dose elimination, we assign a $\operatorname{Beta}(1,1)$ prior to $p_j$ and use all accumulated current-dose observations without the first-cohort data splitting described in Remark~3.1. Let $n_{jt}^{\mathrm{all}}$ and $y_{jt}^{\mathrm{all}}$ denote the corresponding cumulative numbers of patients and DLTs, respectively. The posterior distribution is
\begin{equation}
p_j\mid n_{jt}^{\mathrm{all}},y_{jt}^{\mathrm{all}}
\sim \operatorname{Beta}(y_{jt}^{\mathrm{all}}+1,n_{jt}^{\mathrm{all}}-y_{jt}^{\mathrm{all}}+1).
\end{equation}
Following the fixed BOIN criterion, dose $j$ and all higher doses are eliminated if
\begin{equation}
\Pr(p_j>\phi\mid n_{jt}^{\mathrm{all}},y_{jt}^{\mathrm{all}})>0.95
\end{equation}
and $n_{jt}^{\mathrm{all}}\geq 3$.  Eliminated doses are excluded from subsequent dose assignment and MTD selection. The trial stops early for excessive toxicity if the lowest dose is eliminated.

The trial also stops when the maximum sample size of 36 patients is reached. In addition, the trial stops when at least 12 patients have been treated at a single dose and the dose-assignment rule recommends staying at that dose.

At the end of the trial, the final MTD is selected using the fixed BOIN isotonic regression procedure. Isotonic estimates of the toxicity probabilities are obtained from the full accumulated data using the pooled-adjacent-violators algorithm. Among treated and non-eliminated doses, the dose with an estimated toxicity probability closest to $\phi$ is selected as the MTD. If multiple doses have the same isotonic estimate, the highest dose is selected when the estimate is below $\phi$, and the lowest dose otherwise. No MTD is selected if the trial is terminated because of excessive toxicity.

\subsection{CB-BOIN Dose-Finding Algorithm}
\label{app:cbboin-algorithm}

This subsection summarizes the implementation of CB-BOIN, including the fixed BOIN lead-in, cross-dose borrowing, adaptive dose assignment, and final MTD selection. The procedure is presented in Algorithm~\ref{alg:cbboin}.

\begin{algorithm}[htbp]
\caption{CB-BOIN dose-finding algorithm}
\label{alg:cbboin}
\begin{algorithmic}[1]
\STATE \textbf{Specify} the target toxicity probability $\phi$, reference probabilities $\phi_1$ and $\phi_2$, logistic model prior, borrowing parameters $\delta_-$ and $\delta_+$, cohort size, and stopping criteria.
\STATE \textbf{Initialize} the trial at dose level $j=1$ and calculate the fixed BOIN boundaries $\lambda_e^{(0)}$ and $\lambda_d^{(0)}$.
\WHILE{the trial is ongoing}
    \STATE Treat the next cohort at dose $j$ and update the cumulative DLT observations at all treated doses.
    \STATE Apply the fixed BOIN safety and stopping rules using all accumulated observations. Terminate enrollment if a stopping criterion is met.
    \IF{the trial is ongoing}
        \IF{dose level 3 has not yet been treated}
            \STATE Use all current-dose observations to compute $\widehat p_{jt}$ and set $\lambda_{e,jt}=\lambda_e^{(0)}$ and $\lambda_{d,jt}=\lambda_d^{(0)}$.
        \ELSE
            \STATE Allocate observations to the logistic model and local BOIN likelihood according to the first-cohort data-splitting rule in Remark~3.1.
            \STATE Fit the cross-dose logistic model using $D_t^{(-j)}$ via P\'olya--Gamma Gibbs sampling.
            \STATE Compute $\widehat p_{jt}^{\mathrm{pred}}$ and the Rao--Blackwellized predictive region probabilities $\widehat q_{k,jt}$, $k=0,1,2$.
            \STATE Calculate the borrowing weight $w_{jt}$ using Equation (12) and construct the adaptive prior probabilities $\widetilde\pi_{k,jt}$ using Equation (13) in the main text.
            \STATE Calculate $\widehat p_{jt}$ from the local BOIN data and update $\lambda_{e,jt}$ and $\lambda_{d,jt}$ using Equation~(14) in the main text.
        \ENDIF
        \IF{$\lambda_{e,jt}<\lambda_{d,jt}$}
            \STATE Escalate if $\widehat p_{jt}\leq\lambda_{e,jt}$, stay if $\lambda_{e,jt}<\widehat p_{jt}\leq\lambda_{d,jt}$, and de-escalate otherwise.
        \ELSE
            \STATE Calculate $\lambda_{12,jt}$ using Equation (16). Escalate if $\widehat p_{jt}\leq\lambda_{12,jt}$ and de-escalate otherwise.
        \ENDIF
        \STATE Assign the next cohort according to the selected action, subject to dose-range restrictions and the fixed BOIN dose elimination rules.
    \ENDIF
\ENDWHILE
\STATE \textbf{Final MTD selection:} Apply the fixed BOIN isotonic regression procedure using all accumulated dose--toxicity observations, subject to the safety rules.
\end{algorithmic}
\end{algorithm}

\section{Simulation Scenarios and Additional Results}
\label{app:simulation}

This section reports the simulation scenarios and results omitted from the main text.

\subsection{Simulation scenarios for $\phi=0.15$}

Table~\ref{tab:scenarios_phi015} reports the true toxicity probabilities for the 16 simulation scenarios under the target DLT rate $\phi=0.15$. The scenarios were adopted from \citet{YuanEtAl2016}.

\begin{table}[htbp]
\centering
\caption{True toxicity probabilities for the 16 simulation scenarios
under the target DLT rate $\phi=0.15$.
Bold values indicate the true MTD.}
\label{tab:scenarios_phi015}

\begingroup
\normalsize
\setlength{\tabcolsep}{8pt}
\renewcommand{\arraystretch}{1.0}

\begin{tabular}{@{}cccccc@{}}
\toprule
& \multicolumn{5}{c}{$\phi=0.15$} \\
\cmidrule(lr){2-6}
Scenario & 1 & 2 & 3 & 4 & 5 \\
\midrule
1  & \textbf{.15} & .20 & .25 & .30 & .40 \\
2  & \textbf{.15} & .23 & .30 & .40 & .50 \\
3  & .10 & \textbf{.15} & .20 & .30 & .40 \\
4  & .10 & \textbf{.15} & .25 & .35 & .50 \\
5  & .05 & \textbf{.15} & .20 & .30 & .40 \\
6  & .05 & \textbf{.15} & .25 & .35 & .50 \\
7  & .04 & .10 & \textbf{.15} & .20 & .30 \\
8  & .04 & .10 & \textbf{.15} & .25 & .40 \\
9  & .02 & .05 & \textbf{.15} & .20 & .30 \\
10 & .02 & .05 & \textbf{.15} & .25 & .40 \\
11 & .01 & .05 & .10 & \textbf{.15} & .20 \\
12 & .01 & .05 & .10 & \textbf{.15} & .25 \\
13 & .01 & .03 & .05 & \textbf{.15} & .20 \\
14 & .01 & .03 & .05 & \textbf{.15} & .25 \\
15 & .02 & .04 & .06 & .10 & \textbf{.15} \\
16 & .01 & .02 & .04 & .05 & \textbf{.15} \\
\bottomrule
\end{tabular}

\endgroup
\end{table}

\subsection{Additional operating characteristics}
\label{app:additional-results}

This subsection presents additional simulation results for the probability of correct MTD selection (PCS), overdose risk, underdose risk, and the proportion of patients treated at the true MTD (MTD allocation), across the four target toxicity probabilities and both prior settings.

\begin{figure}[htbp]
\centering
\includegraphics[width=0.85\linewidth,trim=0 7 0 14,clip]{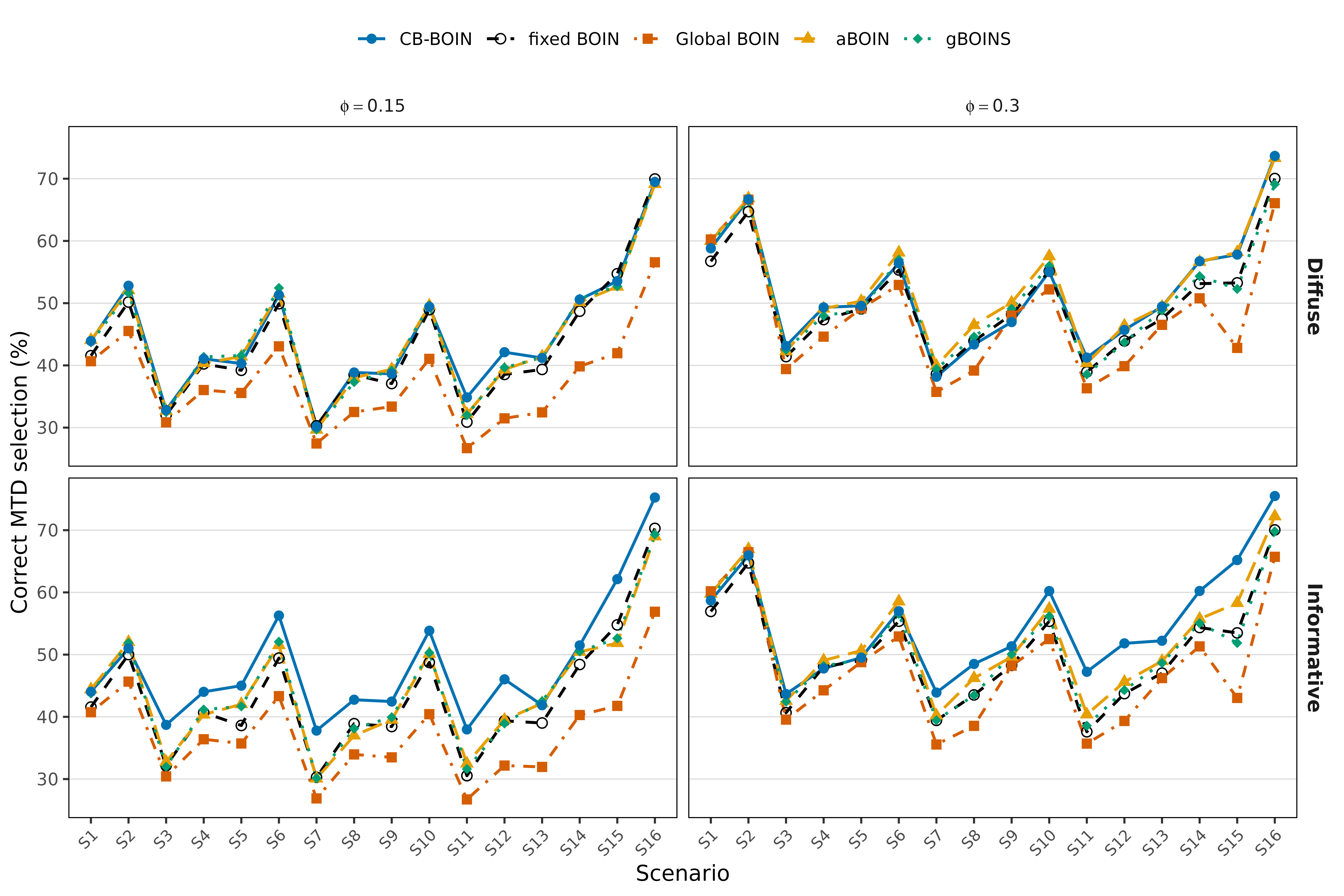}
\caption{PCS across 16 scenarios ($\phi=0.15, 0.30$) for CB-BOIN (blue circles, solid lines) and competing designs (dashed lines): fixed BOIN (black open circles), global BOIN (orange squares), aBOIN (gold triangles), and gBOINS (green diamonds). Top: diffuse prior; bottom: informative prior.}
\label{fig:app-pcs-diffuse}
\end{figure}

\begin{figure}[htbp]
\centering{
\includegraphics[width=0.85\linewidth,trim=0 7 0 15,clip]{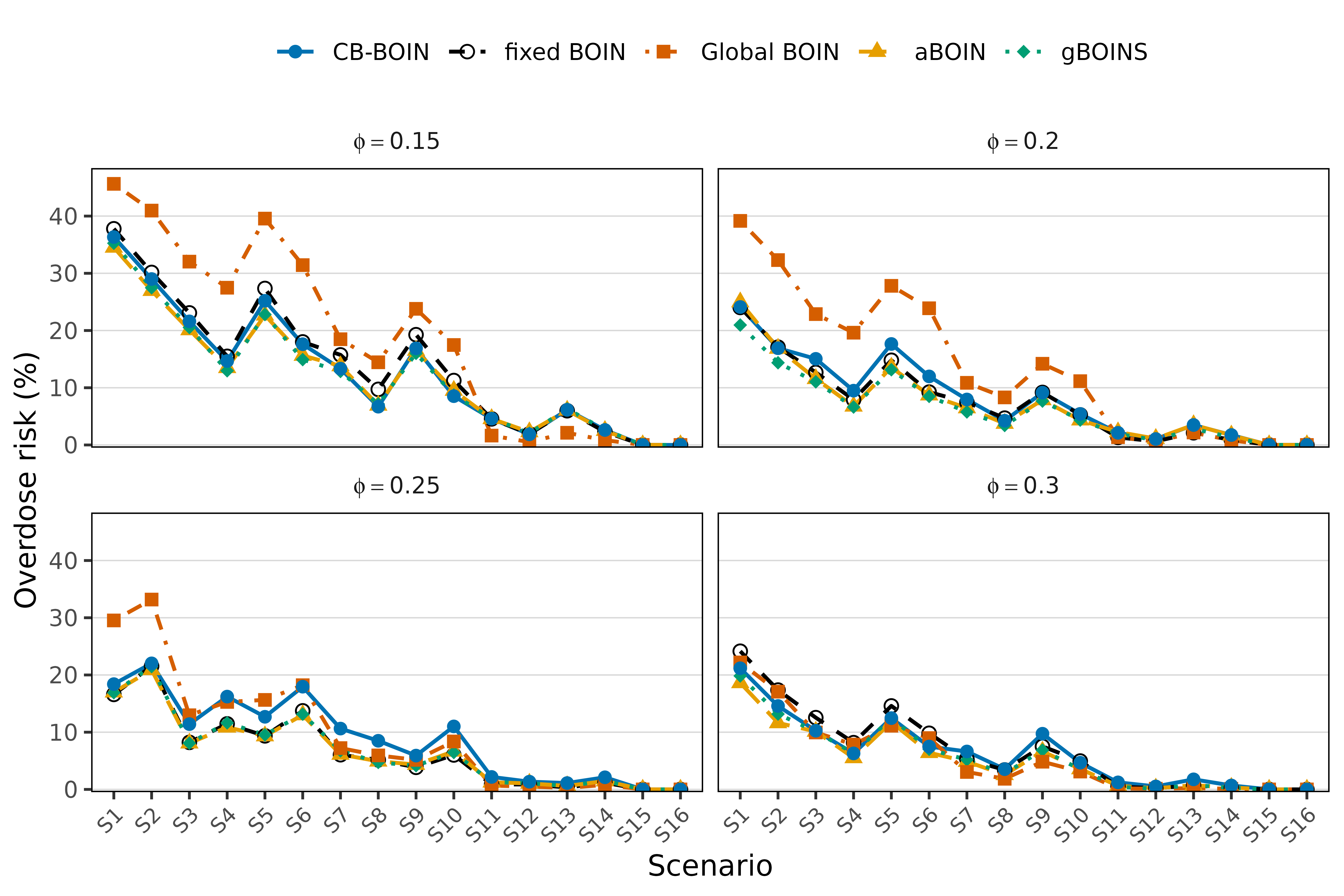}
}
\caption{Overdose risk for CB-BOIN (blue circles, solid lines) and competing designs (dashed lines): fixed BOIN (black open circles), global BOIN (orange squares), aBOIN (gold triangles), and gBOINS (green diamonds), across 16 dose--toxicity scenarios under the diffuse prior.}
\end{figure}

\begin{figure}[htbp]
\centering
\includegraphics[width=0.85\linewidth,trim=0 7 0 14,clip]{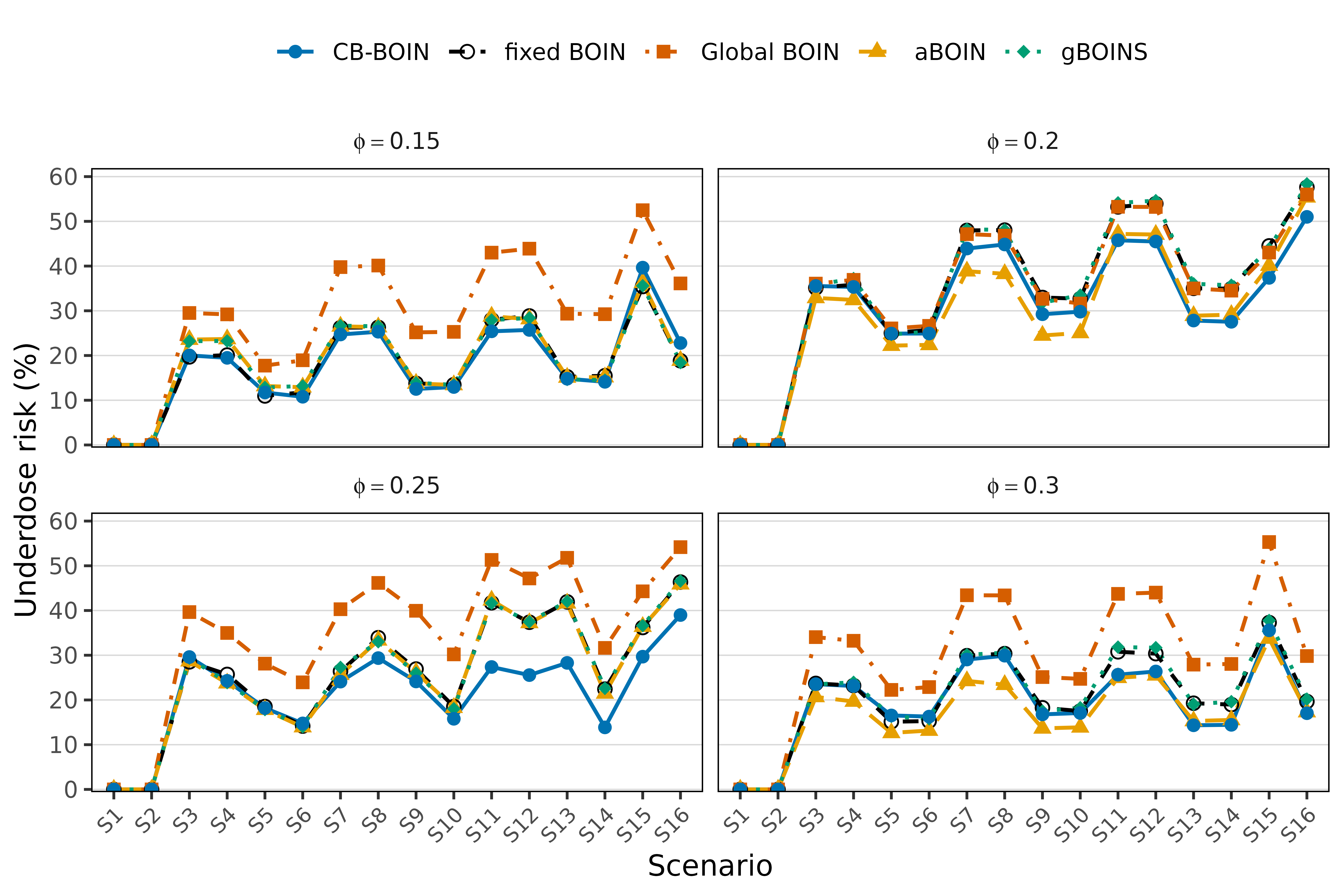}
\caption{Underdose risk for CB-BOIN (blue circles, solid lines) and competing designs (dashed lines): fixed BOIN (black open circles), global BOIN (orange squares), aBOIN (gold triangles), and gBOINS (green diamonds), across 16 dose--toxicity scenarios under the diffuse prior.}
\label{fig:app-underdose-diffuse}
\end{figure}

\begin{figure}[htbp]
\centering
\includegraphics[width=0.85\linewidth,trim=0 7 0 14,clip]{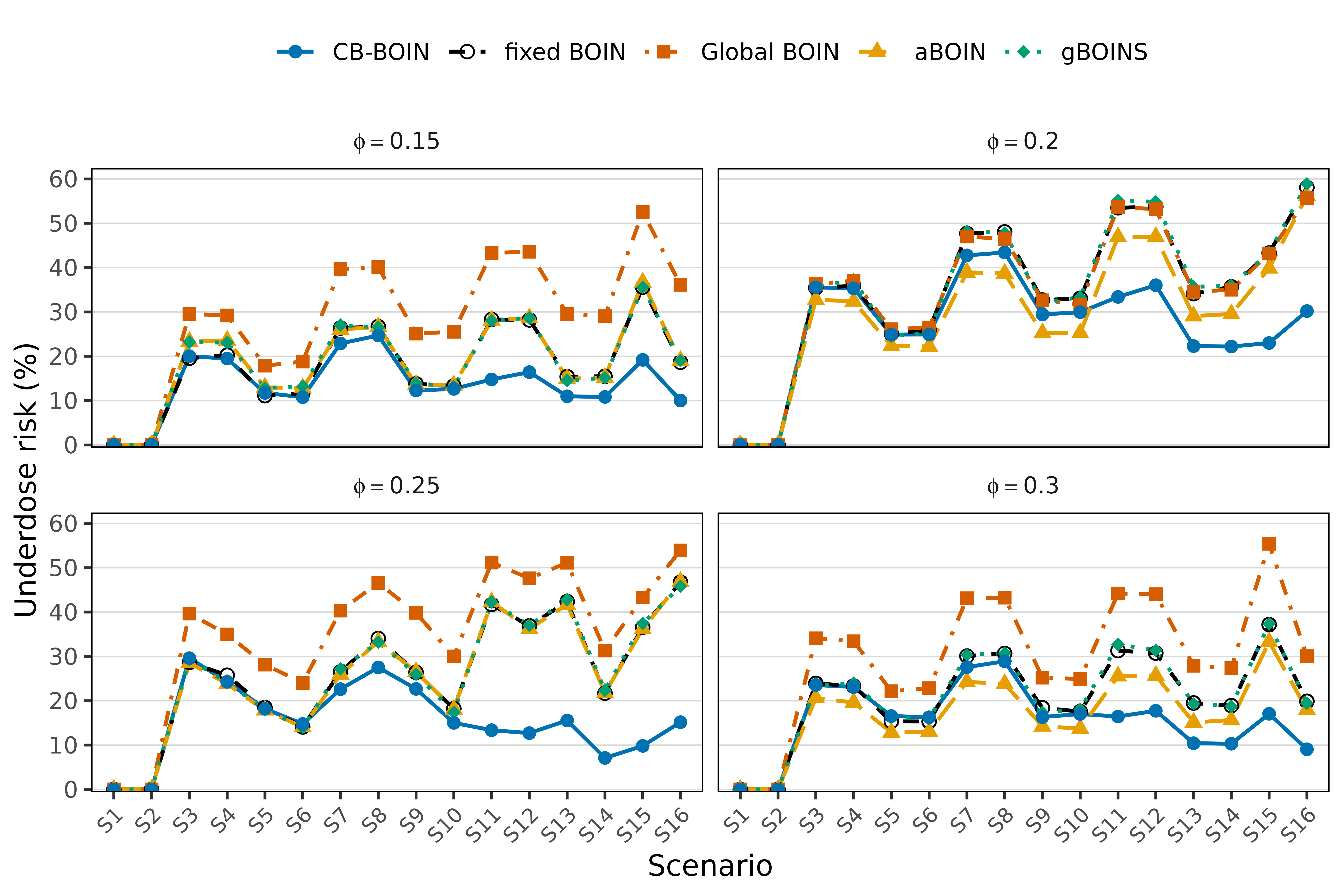}
\caption{Underdose risk for CB-BOIN (blue circles, solid lines) and competing designs (dashed lines): fixed BOIN (black open circles), global BOIN (orange squares), aBOIN (gold triangles), and gBOINS (green diamonds), across 16 dose--toxicity scenarios under the informative prior.}
\label{fig:app-underdose-informative}
\end{figure}

\begin{figure}[htbp]
\centering
\includegraphics[width=0.85\linewidth,trim=0 7 0 14,clip]{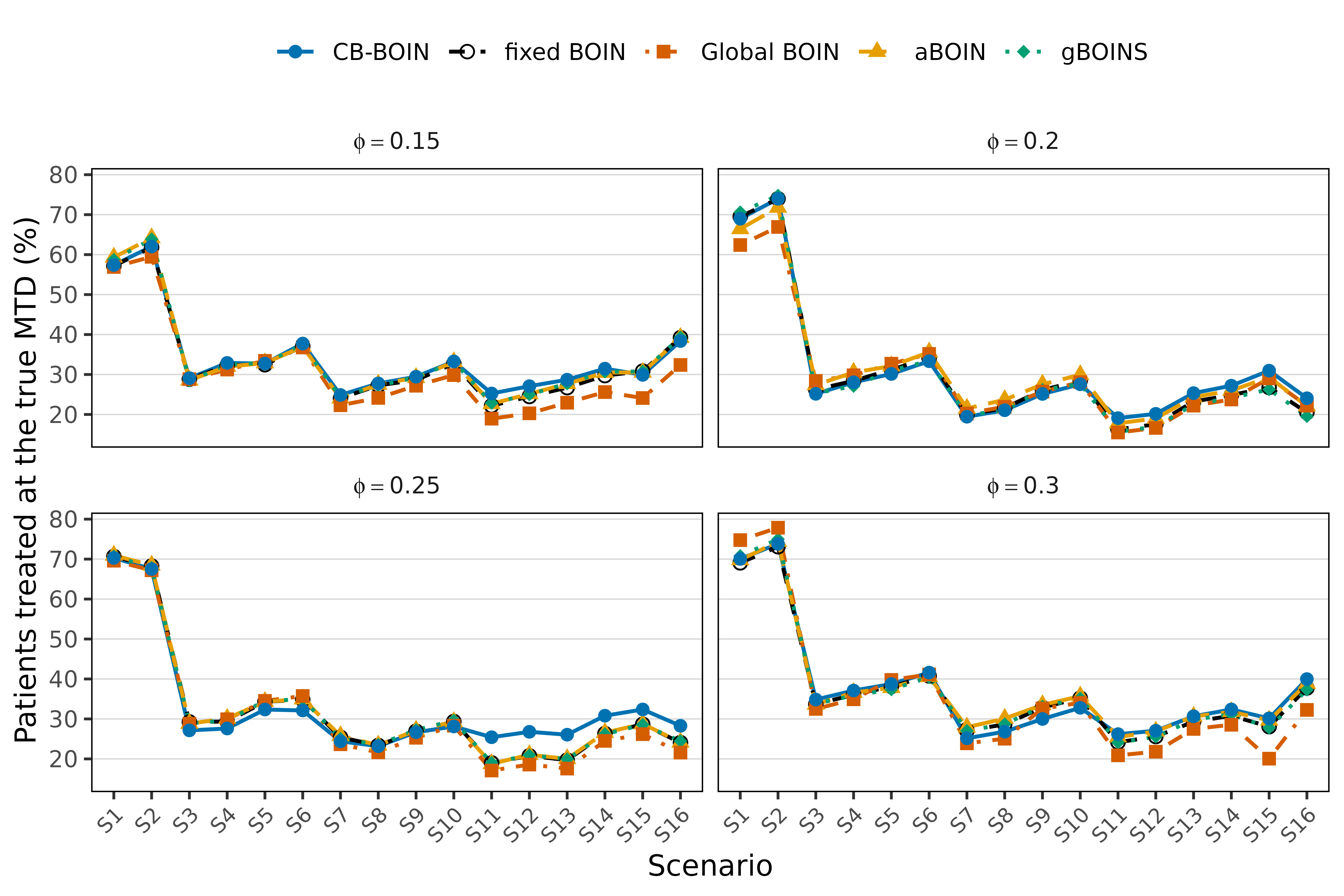}
\caption{Proportion of patients treated at the true MTD for CB-BOIN (blue circles, solid lines) and competing designs (dashed lines): fixed BOIN (black open circles), global BOIN (orange squares), aBOIN (gold triangles), and gBOINS (green diamonds), across 16 dose--toxicity scenarios under the diffuse prior.}
\label{fig:app-proportion-diffuse}
\end{figure}

\begin{figure}[htbp]
\centering
\includegraphics[width=0.85\linewidth,trim=0 7 0 14,clip]{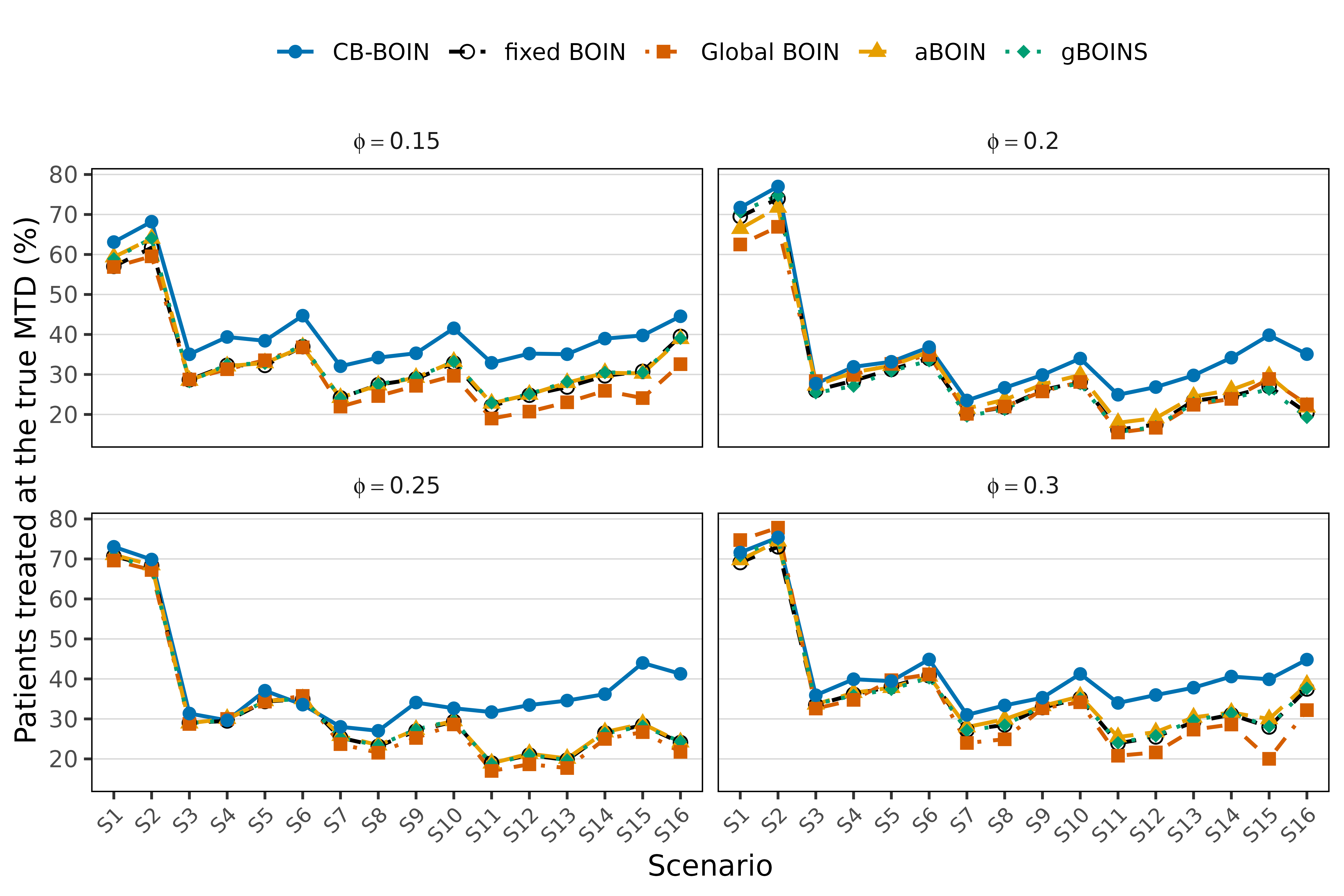}
\caption{Proportion of patients treated at the true MTD for CB-BOIN (blue circles, solid lines) and competing designs (dashed lines): fixed BOIN (black open circles), global BOIN (orange squares), aBOIN (gold triangles), and gBOINS (green diamonds), across 16 dose--toxicity scenarios under the informative prior.}
\label{fig:app-proportion-informative}
\end{figure}

\bibliographystyle{plainnat}
\bibliography{bibliography}